\documentclass[conference]{IEEEtran}
\IEEEoverridecommandlockouts

\usepackage{physics}
\usepackage{algorithmic}
\usepackage{multirow}
\usepackage{amsthm}
\usepackage{enumitem}
\usepackage{tikz}
\usepackage[ruled]{algorithm2e}
\usepackage{cite}
\usepackage[hidelinks]{hyperref}

\newcommand*\circled[1]{\tikz[baseline=(char.base)]{
            \node[shape=circle,draw,inner sep=0.5pt, fill=white, text=black] (char) {#1};}}
\newcommand*\bcircled[1]{\tikz[baseline=(char.base)]{
            \node[shape=circle,draw,inner sep=0.5pt, fill=black, text=white] (char) {#1};}}

\newcommand{\ignore}[1]{}

\definecolor{aliceblue}{rgb}{0.94, 0.97, 1.0}
\usepackage{xcolor}
\usepackage{tcolorbox}
\tcbset{width=1\columnwidth,boxrule=1pt,colback=aliceblue,arc=1pt,left=2pt,right=2pt,boxsep=0.5pt}

\newtcolorbox{hintbox}[2][]
{
  colframe = oldaliceblue!100,
  colback  = oldaliceblue!5,
  boxsep=2pt,
  width=\dimexpr\columnwidth\relax, 
  coltitle = oldaliceblue!20!black,
  title    = #2,
  #1,
}

\def\BibTeX{{\rm B\kern-.05em{\sc i\kern-.025em b}\kern-.08em
    T\kern-.1667em\lower.7ex\hbox{E}\kern-.125emX}}
\begin{document}

\title{HINT: Reducing Memory Overheads in a Disaggregated Quantum Memory Hierarchy
}

\author{\IEEEauthorblockN{Suhas Vittal}
\IEEEauthorblockA{\textit{School of Computer Science} \\
\textit{Georgia Institute of Technology}\\
Atlanta, United States \\
suhaskvittal@gatech.edu}
\and
\IEEEauthorblockN{Moinuddin Qureshi}
\IEEEauthorblockA{\textit{School of Computer Science} \\
\textit{Georgia Institute of Technology}\\
Atlanta, United States \\
moin@cc.gatech.edu}
}

\maketitle

\thispagestyle{plain}
\pagestyle{plain}

\begin{abstract}

    \textit{Fault-Tolerant Quantum Computers (FTQCs)} use error correction to protect
    program qubits throughout program execution.
    Modern FTQC architectures use the surface code for computation. 
    However, as the surface code inefficiently stores program qubits, 
    FTQCs instead use \textit{Quantum Low Density Parity Check (QLDPC)} codes for 
    efficiently storing idle program qubits. 
    The surface code compute subsystem and QLDPC code memory subsystem
    form a memory hierarchy.
    Ideally, the compute subsystem should be
    fast to maximize performance. 
    The memory subsystem should have high capacity 
    to store many program qubits. Unfortunately, no single hardware platform currently
    supports both high instruction throughput and high capacity.


    In this paper, we study FTQCs with a disaggregated memory hierarchy, where the compute
    subsystem is implemented using hardware capable of high instruction throughput 
    (e.g., superconducting) and
    the memory subsystem is implemented using hardware capable of achieving high capacity
    (e.g., neutral atom).
    In a \textit{disaggregated FTQC (DA-FTQC)}, the memory subsystem is $1000\times$ slower
    than the compute subsystem.
    Our studies find that high memory access latency coupled with suboptimal memory access
    scheduling causes DA-FTQCs to be $13.4\times$ slower than an idealized (fast and high
    capacity) FTQC.
    To this end, we propose the \textit{High-Intensity (HINT)}
    memory access scheduler.
    HINT optimizes the memory stream for (1)~\textit{compute intensity}, or the amount of computation
    done per memory access, and (2)~\textit{memory-level parallelism}, or the amount of memory accesses
    done concurrently.
    HINT reduces the slowdown of a DA-FTQC relative to ideal from $13.4\times$ to $1.8\times$, bridging
    $93.7\%$ of the performance gap.
    
\end{abstract}


\section{Introduction}




\begin{figure*}[!htb]
    \centering
    \includegraphics[width=\textwidth]{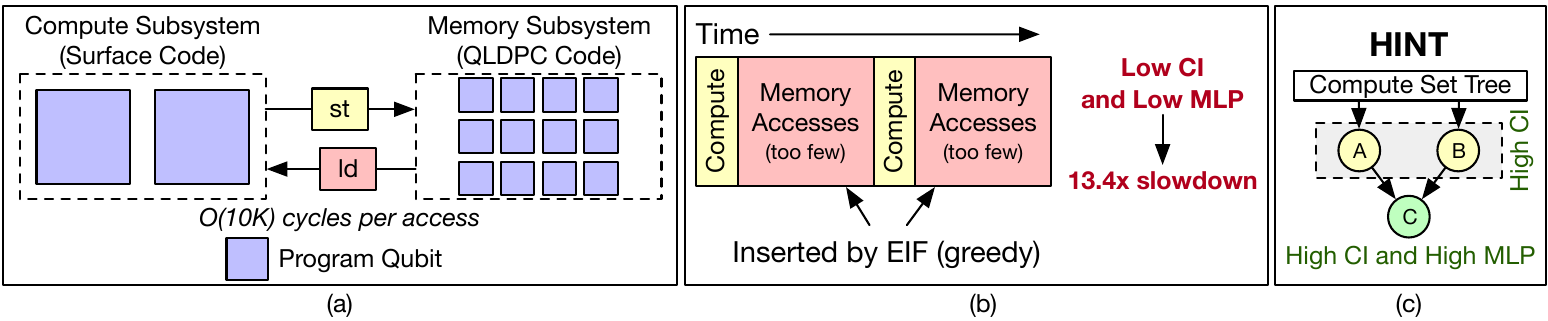}
    \vspace{-0.25in}
    \caption{\textbf{(a)}~Overview of a disaggregated FTQC
                    architecture, which uses different hardware substrates for
                    the compute and memory subsystems.
                    The memory subsystem is $1000\times$ slower than the compute subsystem
                    owing to the difference in hardware gate latencies.
    \textbf{(b)}~EIF's greedy decisions cause memory overheads to
                dominate program execution. This causes a $13.4\times$
                slowdown on DA-FTQCs.
    \textbf{(c)}~Overview of HINT.
                    HINT uses the Compute Set Tree to identify multiple decisions
                    with high compute intensity.
                    Then, it coalesces these decisions to produce new decisions
                    with both high compute intensity and MLP.}
    \label{fig:intro}
    \vspace{-0.15in}
\end{figure*}

\textit{Quantum Error Correction (QEC)} remains the most promising path to
achieving useful quantum advantage as physical hardware is too erroneous
to reliably accelerate applications of
interest~\cite{shor1999_polynomial, kivlichan2020_qsim_electrons,
childs2018_first_qsim, reiher2017_nitrogen_fixation, gidney2021_rsa_factorization,
lee2021_qchem_tensor_contract}.
QEC codes protect program
information by encoding many erroneous \textit{physical qubits} into a
\textit{logical block} containing one or more fault-tolerant \textit{logical
qubits}~\cite{shor1995_qec, dennis2001_surface_codes, bravyi2023_gross_codes,
calderbank1996_css_codes}.
Using more physical qubits to encode a block increases the redundancy, or
\textit{code distance (d)}, of the QEC code, thus suppressing the logical error
rate.
Carefully manipulating the physical qubits within a code block affects the state
of the resident logical qubits.
Such \textit{logical operations} occur at the granularity of 
$d$ error correction cycles,
so an operation's latency increases with the code distance.

\textit{Fault-Tolerant Quantum Computers (FTQCs)} leverage QEC during program
execution to protect program information.
Modern FTQCs are \textit{hybrid-code} architectures that have separate
compute and memory subsystems, and each subsystem implements a different
QEC code~\cite{viszlai2026_qsieve, stein2025_hetec}.
The compute subsystem is implemented using surface codes, as surface code
computation is straightforward and highly optimized~\cite{fowler2012_surface,
gidney2021_rsa_factorization, litinski2019_game_of_surface_codes,
horsman2012_surface_code_lattice_surgery}.
However, a distance $d$ surface code requires $2d^2$ physical qubits to encode
a single logical qubit.
As surface codes have a poor encoding rate, hybrid-code FTQCs use high-rate
\textit{Quantum Low-Density Parity Check (QLDPC)} 
codes
to implement
a high-capacity memory subsystem~\cite{tillich2013_hgp_codes,
breuckmann2021_balanced_product_codes, higgott2023_hyperbolic_floquet_codes,
bravyi2023_gross_codes, ye2025_trapped_ion_chains, leverrier2015_expander_codes,
vittal2024_fpn}.
These high-rate codes encode multiple logical qubits within a logical block and are
$10\times$ to $100\times$ more efficient than the surface code.
Note that computation using such codes is challenging~\cite{krishna2025_qldpc_limits},
so they are only used for storage. 
Throughout program execution, the FTQC can transfer program qubits
between the compute and memory subsystems via \textit{load} and \textit{store}
operations to the QLDPC code.
For brevity, we use FTQC to imply a hybrid-code FTQC architecture.

\vspace{0.05in} \noindent
\textbf{A Case for Heterogeneous Hardware:}
As many promising applications have millions of gates and hundreds of qubits,
FTQCs should have high instruction throughput and high capacity. 
An FTQC that
fails either criterion provides limited utility over classical
computers~\cite{mcardle2025_fast_for_the_curious}. 
The hardware platform used to
implement an FTQC affects both criteria. 
\textit{Superconducting} qubits facilitate
high instruction throughput as their gate latencies are low, which contributes
to a short error correction cycle~\cite{sycamoredatasheet, ibm2022_sherbrooke}.
However, QLDPC codes are challenging to
implement on superconducting qubit platforms
as they have dense (6-ary or 8-ary) and non-planar 
connectivity~\cite{bravyi2023_gross_codes, vittal2024_fpn, tremblay2022_hgp_multilayer}.
Unfortunately, existing implementations on superconducting
quantum processors are rather erroneous and have physical error rates
above 1\%~\cite{wang2026_gross_code_demo, gent2025_ibm_loon_progress}.
\textit{Neutral atom and trapped ion} qubits support all-to-all
connectivity and thus are well-suited for QLDPC 
codes~\cite{patel2022_geyser, tan2024_neutral_atom_compilation,
murali2020_ion_trap, pino2020_qccd, khan2025_moveless, jones2026_ion_trap_sc,
viszlai2026_qsieve, poole2025_architecture, ye2025_trapped_ion_chains}. 
However, neutral atom and trapped ion qubits have long gate latencies, which results in
long error correction cycles and thus low performance.
These systems take months or years for the same
workloads that superconducting qubits can complete in 
hours or days~\cite{reiher2017_nitrogen_fixation, 
                    mcardle2025_fast_for_the_curious, 
                    ismail2025_star_neutral_atom, 
                    gidney2025_rsa_factorization,
                    webster2026_pinnacle,
                    cain2026_oratomic_10k_shor,
                    babbush2026_ecc,
                    haner2026_ionq_ecc256}.

\vspace{0.05in}\noindent 
\textbf{Disaggregated FTQCs:}
To date, {\em no single hardware platform facilitates both
high instruction throughput and high storage capacity.}
Given these limitations, we study
FTQCs with \textit{disaggregated memory hierarchies}, where
the compute and memory subsystems are implemented using
the hardware substrate best suited for each. 
Figure~\ref{fig:intro}(a) shows an overview of an FTQC with a disaggregated memory hierarchy,
or a \textit{Disaggregated FTQC (DA-FTQC)}.
The compute subsystem is implemented using a substrate with low
gate latencies (e.g., superconducting) to maximize instruction throughput.
The memory subsystem is implemented using a substrate with dense connectivity
(e.g., neutral atom) to facilitate QLDPC codes.
This mirrors conventional systems, where fast on-chip memory (SRAM) is used
for computation and dense off-chip memory (DRAM) is used for storage.

\vspace{0.05in}\noindent 
\textbf{Enabling Technology for DA-FTQC is Becoming Practical:} 
Architecting DA-FTQCs requires \textit{optical transduction} to distribute
physical EPR pairs between the two hardware substrates.
Current transducers achieve conversion rates between 400Hz and 2kHz,
and both the U.S. government and industry are actively funding efforts to develop designs with conversion
rates faster than 50kHz~\cite{zhao2024_transducer_470hz,
            xu2024_transducer_5khz,
            ibm_cisco_quantum_network_2025,
            ibm_cisco_transduction_rfp_2026,
            darpa_harq_2025}.
DA-FTQCs do not need very fast transducers, as the transducer must only
operate as fast as the memory subsystem can serve memory accesses.
Although the modeled peak physical EPR distribution rate is 652.4Hz,
a rate of about 533Hz saturates the performance of a disaggregated memory hierarchy.
While achieving this end-to-end distribution rate requires more research,
we anticipate that these advancements are achievable in the
next several years.

\vspace{0.05in}\noindent 
\textbf{Key Challenge for DA-FTQC:} 
A substantial implementation challenge when architecting DA-FTQCs is overcoming their high memory
access latencies.
The speed mismatch between the error correction cycles of the compute
and memory subsystems is about $1000\times$.
So, a load to the memory subsystem will take tens of thousands
of compute cycles to serve.
We find that due to high memory access latency, a DA-FTQC
is $13.4\times$ slower than an idealized FTQC
with both high speed and high capacity.
\textit{The goal of this paper is to mitigate the latency overheads of accessing
the disaggregated memory subsystem.}

\vspace{0.05in}\noindent
\textbf{Memory Accesses in Quantum Programs:}
Performing operations on program qubits residing in the memory subsystem
requires loading these program qubits into the compute subsystem.
Memory accesses, such as loads and stores, are inserted into a quantum
program during compilation by the compiler's \textit{memory access scheduler}.
During instruction scheduling, the compiler completes
as many compute instructions (e.g., $CX$, $T$) as possible using program
qubits within the compute subsystem.
Eventually, the compiler will exhaust all such instructions, and scheduling
more instructions will require operating on program qubits currently residing
in the memory subsystem.
Thus, the compiler will invoke its memory access scheduler, which inserts
loads and stores to modify the contents of the compute subsystem.
We refer to each invocation of the memory access scheduler 
as a \textit{scheduling epoch}.

To the best of our knowledge, all prior works use
the \textit{Earliest Instruction First (EIF)} 
scheduler~\cite{viszlai2026_qsieve, stein2025_hetec, kobori2025_lsqca}. 
During each scheduling epoch, EIF inserts the fewest memory accesses
required to complete the next pending compute instruction.
EIF, as described in prior work, does not use any lookahead
to inform its scheduling decisions, so its decisions are only informed
by the oldest pending instructions in the program.
Figure~\ref{fig:intro}(b) shows the impact of EIF's greedy
scheduling decisions on DA-FTQC performance.
On DA-FTQCs, where memory access latency is high, 
our studies find that EIF causes a $13.4\times$
slowdown compared to an idealized FTQC.

    \begin{figure*}[!htb]
        \centering
        \includegraphics[width=0.85\textwidth]{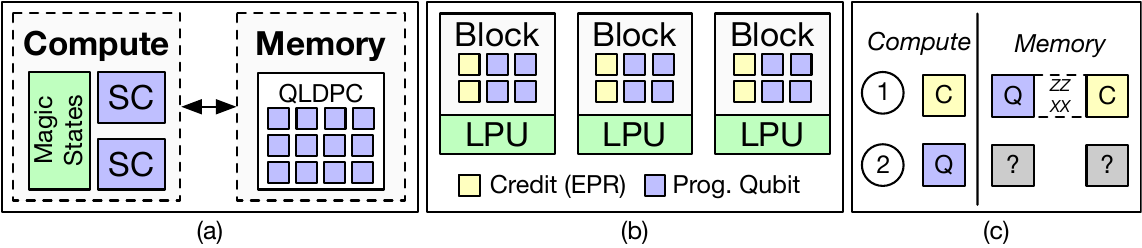}
        \vspace{-0.1in}
        \caption{(\textbf{a})~Modern FTQCs organize their data into a compute subsystem implemented
                                using surface codes and a memory subsystem implemented using high-rate
                                QLDPC codes.
                 (\textbf{b})~A credit-based quantum memory subsystem stores EPR pairs as credits alongside
                        program qubits in each QLDPC code block.
                        When the memory system must serve a load, it consumes a credit
                        using the LPU to teleport the program qubit into the compute subsystem.
                 (\textbf{c})~Operations required for a load operation.
                        Within the memory block, the FTQC uses the LPU to perform $XX$ and $ZZ$ measurements
                        between an EPR qubit and the target program qubit.
                        This teleports the program qubit's state onto the other EPR qubit in the pair which
                        resides in the compute subsystem.}
        \label{fig:ftqc_organization_and_memory}
        \vspace{-0.2in}
    \end{figure*}

\vspace{0.05in} \noindent
\textbf{Improving Memory Access Scheduling:}
Our goal is to design a memory access scheduler which mitigates the slowdowns
caused by memory access latency. 
Our analyses show that EIF is deficient in two metrics.
First, we find that EIF-compiled programs have low \textit{compute intensity (CI)}, which is the
ratio of compute instructions to memory instructions.
Compute intensity encapsulates the amount of ``useful work" the program does:
higher is better.
Second, during each scheduling epoch, EIF schedules a few memory accesses, so EIF-compiled
programs have low \textit{memory-level parallelism (MLP)}, which is the amount of concurrent
accesses to memory~\cite{qureshi2006_mlp_aware_cache_repl}.
If MLP is higher, then the FTQC can amortize the latency of multiple accesses by issuing them
in parallel.

To this end, we propose the \textit{High-Intensity (HINT)} memory access scheduler
which balances compute intensity and memory-level parallelism.
An overview of HINT is shown in Figure~\ref{fig:intro}(c).
HINT examines thousands of pending instructions and uses them
to build a 
data structure known as a \textit{Compute Set Tree (CST)}.
Each node in the CST corresponds to a possible scheduling decision for
HINT.
Once the CST is built, HINT coalesces CST nodes to produce high-MLP scheduling decisions.
Finally, HINT scores all decisions according to their compute intensity and MLP and
chooses the decision with the best score.
HINT improves compute intensity and MLP by $7.4\times$ and $2.2\times$ over EIF 
and reduces DA-FTQC slowdowns to only $1.8\times$,
closing 93.7\% of the performance gap between DA-FTQCs and idealized FTQCs.

\vspace{0.05in} \noindent
\textbf{Contributions:}
Our contributions are as follows:

\begin{enumerate}
[leftmargin=0.15cm,itemindent=0.5cm,labelwidth=\itemindent,labelsep=0cm, align=left, itemsep=0.1cm, listparindent=0.5cm, topsep=0.1cm]
    \item To the best of our knowledge, this is the first work to study memory bottlenecks in 
    disaggregated quantum memory.
    \item We identify that the primary bottleneck in DA-FTQCs is not the rate of 
            physical EPR generation via microwave-to-optical transduction, but
            rather high memory access latency.
    \item We identify that optimizing for compute intensity is critical for
    amortizing memory-related overheads.
    \item We propose the \textit{High-Intensity (HINT)} scheduler which optimizes
        the memory stream for compute intensity and memory-level parallelism.
\end{enumerate}

\section{Background and Motivation}

\subsection{Primer on Quantum Error Correction (QEC)}
    QEC codes encode multiple physical qubits into a logical block containing
    one or more logical qubits.
    These physical qubits are divided into \textit{data qubits}, which encode
    program information, and \textit{parity qubits}, which detect errors on
    data qubits.
    Parity qubits are leveraged during \textit{syndrome extraction}, which
    involves executing a physical quantum circuit to entangle the data qubits
    with parity qubits.
    At the end of syndrome extraction, the parity qubits are measured to obtain
    a bitstring known as a \textit{syndrome}.
    Generally, the rate at which operations can be executed by QEC codes is dictated
    by the rate of syndrome extraction.
    Hence, one instance of syndrome extraction constitutes one \textit{error
    correction cycle}.

\subsection{Fault-Tolerant Quantum Computation}
    In this paper, we study \textit{Fault-Tolerant Quantum Computers (FTQCs)},
    which use QEC to protect program information from errors during program
    execution.
    Figure~\ref{fig:ftqc_organization_and_memory}(a) shows the high-level architecture of an FTQC.
    FTQCs primarily use the \textit{surface code} to perform computation, as
    surface code computation is well understood~\cite{fowler2012_surface,
    gidney2025_rsa_factorization, viszlai2026_qsieve, stein2025_hetec}.
    Quantum gates, like $H$ and $CX$ gates, can be performed by manipulating
    the surface code using lattice surgery~\cite{horsman2012_surface_code_lattice_surgery,
    litinski2019_game_of_surface_codes}.
    However, the surface code cannot natively implement $T$ gates which are
    necessary for useful quantum computation.
    Instead, performing a $T$ gate requires producing \textit{magic states}.
    Magic states are logical qubits that must be entangled with program qubits
    to perform $T$ gates~\cite{gidney2024_cultivation, litinski2019_msd}.
    High-fidelity magic states are produced by \textit{magic state factories}
    that continuously run \textit{cultivation} and \textit{distillation}
    protocols.
    
    A distance $d$ surface code requires $2d^2$ physical qubits to encode a
    single logical qubit.
    For realistic distances ($d \geq 21$), the spatial overheads of the surface
    code are rather high (about 1K physical qubits per logical qubit).
    Thus, storing idle program qubits using the surface code is suboptimal.
    Instead, FTQCs leverage  high-rate
    \textit{Quantum Low Density Parity Check (QLDPC)}
    codes to store idle program qubits.
    QLDPC codes are $10\times$ to $100\times$ more storage-efficient than the
    surface code as they encode multiple logical qubits within a single logical
    block~\cite{tillich2013_hgp_codes, 
                breuckmann2021_balanced_product_codes,
                higgott2023_hyperbolic_floquet_codes, 
                bravyi2023_gross_codes,
                ye2025_trapped_ion_chains, 
                leverrier2015_expander_codes,
                vittal2024_fpn}.
    However, computation within QLDPC code blocks is often
    challenging~\cite{krishna2025_qldpc_limits}, so QLDPC codes are often 
    operated as main memory~\cite{xu2024_const_overhead_ftqc,
                                    cain2026_oratomic_10k_shor}.
    While there are many families of QLDPC codes, this paper assumes
    that the memory subsystem is implemented using \textit{Bivariate Bicycle
    (BB)} codes as BB codes have been studied extensively 
    in prior work~\cite{viszlai2026_qsieve,
                        stein2025_hetec, 
                        bravyi2023_gross_codes,
                        yoder2025_tour_de_gross,
                        poole2025_architecture}.

\subsection{Memory Subsystems in Monolithic FTQCs}
    Throughout program execution, program qubits can be loaded from, and stored
    to, the memory subsystem.
    However, as quantum information cannot be copied (due to the no-cloning
    theorem), loads and stores destroy the source memory location.
    Hence, the quantum memory hierarchy is an \textit{exclusive} hierarchy:
    a program qubit can only be present in one level of the hierarchy at
    any point in time.
    For brevity, we discuss loads as stores require virtually identical operations.

    Historically, loading from a quantum memory involved entangling a logical qubit
    within the memory with some ancilla qubit (e.g., a surface code) outside the
    memory~\cite{viszlai2023_bb_codes, cohen2022_ldst, bravyi2023_gross_codes}.
    Unfortunately, this implementation is suboptimal as surface code routing contention
    can greatly increase memory access latency.
    Instead, modern memory subsystems are \textit{credit-based}~\cite{cain2026_oratomic_10k_shor}.
    In a credit-based memory system, memory accesses cannot occur unless a ``credit"
    is available.
    In the context of a quantum memory system, these credits are logical EPR pairs, such
    that one qubit in the EPR pair resides in the QLDPC code block and the other qubit resides
    in a buffer within the compute subsystem.
    The tradeoff of using a credit-based quantum memory system is that each QLDPC code block
    must support basic computation, namely pairwise $XX$ and $ZZ$ measurements between any two
    qubits in the code block, using a 
    \textit{Logical Processing Unit (LPU)}~\cite{yoder2025_tour_de_gross, cain2026_oratomic_10k_shor, webster2026_pinnacle}.

    Initializing EPR pairs in a credit-based memory system involves performing a $ZZ$ measurement
    between a $\ket{+}$ ancilla within the QLDPC code block and an external surface code $\ket{+}$ 
    ancilla.
    This transforms the pair of ancillas into an EPR pair (GHZ state).
    The surface code EPR qubit is routed to a buffer in the compute subsystem (i.e., implemented using
    yoked surface codes or some other memory).
    The creation of EPR pairs, or credits, occurs concurrently as the FTQC performs computation.
    Later, the FTQC may consume all credits to perform a burst of memory accesses.
    Consequently, a credit-based memory subsystem exposes a high amount of bandwidth provided enough
    EPR pairs have been produced.

    Once an EPR pair has been established, the FTQC can consume the EPR pair to perform a load
    or store.
    Figure~\ref{fig:ftqc_organization_and_memory}(c) presents a high-level overview of the operations
    involved in a load.
    First, the program qubit and EPR qubit, both resident in the QLDPC code block, perform joint $XX$ and
    $ZZ$ measurements using the LPU.
    These measurements teleport the program qubit onto the other EPR qubit in the pair, which is resident
    in the compute subsystem.
    At the same time, the original memory location is destroyed and collapsed to either $\ket{0}$ or $\ket{1}$
    at random.
    The EPR qubit in the code block suffers the same fate.

\subsection{Limitations of Monolithic FTQCs}
    Ideally, an FTQC should have high instruction throughput and high capacity.
    However, \textit{whether} an FTQC can achieve either depends on the
    underlying hardware platform.
    High instruction throughput generally requires low gate latencies, as the
    length of the error correction cycle is proportional to gate latency.
    High capacity requires using efficient QEC codes to store program qubits,
    such as QLDPC codes, but more efficient codes generally require denser
    hardware connectivity.

    \vspace{0.05in} \noindent
    \textbf{Limitations of Superconducting Qubits:}
        Superconducting systems have low gate latencies, and surface code syndrome
        extraction is very fast on such systems 
        (about $1.1\mu$s)~\cite{sycamoredatasheet,google2024_distance7_sc}.
        However, superconducting qubits cannot easily support the dense and 
        non-planar connectivity requirements for QLDPC codes.
        Historically, superconducting qubits have struggled with dense connectivity
        (larger than 4-ary) due to frequency collisions and crosstalk that degrade
        operation fidelity~\cite{li2021_qsw_hw_codesign, vittal2024_fpn,
        murali2020_crosstalk}.
        Furthermore, supporting non-planar connectivity requires
        architecting 3D-stacked quantum processors where non-planar couplings are
        implemented using through-silicon vias (TSVs)~\cite{yost2020_tsvs,
        yoder2025_tour_de_gross, bravyi2023_gross_codes, rosenberg2017_3d_packaging_qubits,
        mayer2025_3d_superconducting_qubits, tremblay2022_hgp_multilayer}.
        Architecting such processors requires substantial innovations in hardware
        design, and some vendors are hesitant to make the required changes~\cite{gidney2023_yoked_sc}.

        Recent attempts by both industry and academia to
        fabricate the 3D-stacked processors to implement QLDPC codes exemplify the
        practical challenges in reaching the sub-0.1\% infidelities required for
        practical error correction using QLDPC codes~\cite{yoder2025_tour_de_gross}.
        An article from mid-2025 cites IBM engineers who state that the error rates for the Loon processor are an
        order of magnitude too high for error correction, even with hardware innovations discovered
        with prior revisions of the heavy-hexagon architecture~\cite{gent2025_ibm_loon_progress}.
        Reducing these error rates by an order of magnitude is a significant challenge and
        it is unclear how hard it is to achieve the low physical error rates necessary
        for QEC with IBM's proposal~\cite{yoder2025_tour_de_gross}.
        Concurrently, a 2025 demonstration of BB codes on a superconducting
        quantum processor with 6-ary connectivity found a block error rate of 
        77\% for both studied 
        codes~\cite{wang2026_gross_code_demo}\footnote{While the authors 
                                                    report logical error rate per cycle
                                                    per qubit, this metric is misleading. 
                                                    Logical errors within a block are correlated, 
                                                    so error rate per $d$ cycles is the correct 
                                                    metric, which
                                                    is about 77\% for both codes evaluated.}.
        The study also finds that leakage and correlated errors greatly degrade
        logical performance despite post-selection for both errors.
\ignore{
        Note that theoretical proposals for superconducting-based QLDPC code architectures, 
        like Tour de Gross~\cite{yoder2025_tour_de_gross}, often ignore effects like leakage which 
        limit QEC performance on real
        systems~\cite{krinner2022_distance3_demonstration,
                        google2024_distance7_sc,
                        google2023_d5_surface_code}.
}

    \vspace{0.05in} \noindent
    \textbf{Limitations of Neutral Atom and Trapped Ion Qubits:}
        Neutral atom and trapped ion systems effectively support all-to-all connectivity,
        so the connectivity demands of QLDPC codes are not an issue.
        However, these platforms have very long gate latencies.
        Table~\ref{tab:hardware_gate_latencies} compares the gate latencies of superconducting,
        trapped ion, and neutral atom quantum processors from different industrial 
        vendors.
        As shown, trapped ion devices have gate latencies that are at least $1000\times$ longer than
        gate latencies observed in IBM or Google systems.
        Neutral atom gate latencies vary by vendor: Quera's gates are only slightly slower than
        superconducting gates, whereas Atom Computing's are comparable to trapped ions.
        In both cases, readout is hundreds to thousands of times slower.
        Note that in both trapped ion and neutral atom systems, qubit movement, such as ion shuttling or
        atom movement, also consumes significant time.
        For example, in Quera's demonstration of a $d = 5$ surface code~\cite{bluvstein2025_querarb_system},
        although each of the four CNOTs in the syndrome extraction cycle take $270$ns, the parity
        qubits in the surface code patch must be moved to a dedicated zone for readout.
        This movement takes $200\mu$s, so the entire error correction cycle is about $700\mu$s as readout
        takes $500\mu$s.
        In contrast, a surface code cycle 
        on Google Willow is $1.1\mu$s~\cite{google2024_distance7_sc}, 
        so the error correction cycle on Quera's processor is about 
        $637\times$ slower than on Google Willow.

        \begin{table}[!htb]
            \footnotesize
            \caption{Comparison of Hardware Gate Latencies}
            \label{tab:hardware_gate_latencies}
            \vspace{-0.15in}
            \begin{center}
                \begin{tabular}{|c||c|c|c|}
                    \hline
                    Vendor & 1Q & 2Q & Readout \\
                    \hline
                    \hline
                    IBM Heron                                                           & 40ns & 96ns & 1.5$\mu$s \\
                    Google Willow~\cite{google2024_distance7_sc}                        & 25ns & 34ns & 500ns \\
                    \hline
                    IonQ Forte                                                          & 110$\mu$s & 672$\mu$s & not reported \\
                    Oxford Ionics~\cite{smith2025_high_fidelity_single_qubit_gates,
                                        hughes2025_ti_smooth_gates}                     & 35$\mu$s & 226$\mu$s & not reported \\
                    \hline
                    Quera~\cite{bluvstein2025_querarb_system}                           & 1$\mu$s  & 270ns & 500$\mu$s \\
                    Atom Computing~\cite{muniz2025_atom_computing_yb_system}            & 35$\mu$s & 260$\mu$s & 5ms \\
                    \hline
                \end{tabular}
            \end{center}
        \end{table}

        The long error correction cycles inherent to trapped ion and neutral atom processors
        are not conducive to high instruction throughput.
        Applications on neutral atom and trapped ion FTQCs have projected
        runtimes of months or years.
        The same applications have projected
        runtimes of hours or days on superconducting 
        FTQCs~\cite{reiher2017_nitrogen_fixation, 
                    ismail2025_star_neutral_atom,
                    mcardle2025_fast_for_the_curious,
                    webster2026_pinnacle,
                    babbush2026_ecc,
                    haner2026_ionq_ecc256}.
        These long runtimes limit the efficacy of neutral atom and trapped ion FTQCs
        on applications of commercial interest where performance is critical.

\subsection{A Case for Disaggregation}
\begin{figure}[!t]
        \centering
        \includegraphics[width=\linewidth]{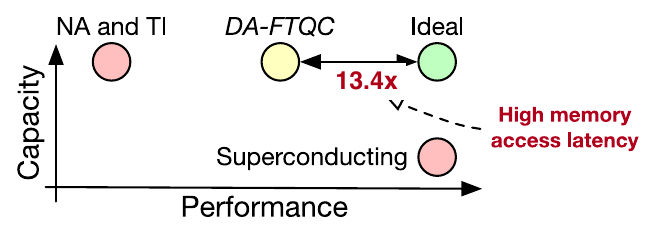}
        \vspace{-0.15in}
        \caption{High-level overview of the performance and capacity characteristics
                    of monolithic FTQCs. 
                    A DA-FTQC has the potential to provide both high capacity and
                    performance, but high memory access latency causes a $13.4\times$ slowdown
                    compared to an idealized system.}
        \label{fig:mono_vs_disagg}
        \vspace{-0.15in}
    \end{figure}

    Figure~\ref{fig:mono_vs_disagg} summarizes the limitations of existing
    hardware platforms.
    Constructing an FTQC using a single type of hardware is either limited by
    low speed or low capacity, and both high speed and high capacity are necessary
    to provide substantial utility
    over classical computers~\cite{mcardle2025_fast_for_the_curious}.
    Given the limitations of using a single hardware substrate, we argue that
    \textit{FTQCs should have a disaggregated memory hierarchy implemented using
    two different hardware substrates (DA-FTQC).}
    For the compute subsystem, the most critical requirement is a fast error
    correction cycle to achieve high instruction throughput.
    Hence, a hardware substrate with low gate latencies, such as superconducting
    qubits, is ideal for the compute subsystem.
    While the sparser connectivity of superconducting qubits limits the use of
    high-rate codes, only a small fraction of the program's memory needs to
    remain in the compute subsystem.
    So, the compute substrate can use surface codes.
    In contrast, the most critical requirement for the memory subsystem is capacity,
    which requires high-rate QLDPC codes and thus dense connectivity.
    Hence, hardware like neutral atom or trapped ion qubits, which natively
    support all-to-all connectivity, are ideal for the memory subsystem.

\subsection{Transduction in DA-FTQCs}
    Performing loads and stores to and from a DA-FTQC's memory subsystem requires
    physical EPR pairs using an optical interconnect.
    This distribution procedure begins by entangling a physical qubit on each
    processor with a photon~\cite{shapourian2025_qdc_infra, 
                                zhao2025_mhz_rate_entanglement, 
                                zhao2025_ghz_reconfig, 
                                zhang2025_switch_qnet}.
    The photons of each processor are transmitted to an intermediate node via
    optical interconnects, which entangle the photons.
    The intermediary measures these photons in a process known as \textit{heralding}.
    If heralding is successful, the physical qubits on each transmitting processor
    are projected into the Bell state and now form a physical ``EPR" pair.
    As this physical EPR pair is noisy, multiple pairs must be consumed to produce
    fewer logical EPR pairs via entanglement 
    distillation~\cite{pattison2025_constant_rate_distillation, ang2024_arquin}.
    As DA-FTQCs generate logical EPR pairs using entanglement distillation 
    (as opposed to surgery in a monolithic FTQC),
    they require little modification to support a credit-based memory system.
    However, unlike a monolithic system, the rate of entanglement distillation
    limits the DA-FTQC's \textit{memory bandwidth}.

    Physical EPR distribution requires an intermediary that will operate in
    the optical regime (THz).
    Consequently, both hardware platforms will need to transmit photons at the
    appropriate frequency.
    Superconducting qubits operate in the microwave regime (GHz), so the frequency
    of the transmitted photons must be converted from the microwave regime to
    the optimal regime: this is known as \textit{microwave-to-optical transduction}.
    While neutral atom and trapped ion systems operate in the optical regime,
    they may need to convert their photons into an appropriate frequency band using
    a transducer~\cite{ionq_remote_entanglement_2024, saha2025_atom_entanglement}.
    The rate of transduction, or transducer frequency, determines a DA-FTQC's
    physical EPR distribution rate.
    In turn, the physical EPR distribution rate influences how fast the DA-FTQC
    can distill logical EPR pairs and the bandwidth of the memory subsystem.
    Transducers in recent literature achieve conversion rates of 400Hz to
    2kHz~\cite{zhao2024_transducer_470hz,
                xu2024_transducer_5khz}.
    Conversion losses, photon losses, and unsuccessful heralding will thus
    reduce the effective physical EPR distribution rate beneath the conversion rate
    of the transducers.

    Despite these challenges, we note the following enabling factors.
    \textit{First}, the transducers must only operate as fast as the memory
    subsystem can serve loads to avoid degrading performance.
    For example, a neutral-atom-based memory subsystem will take about
    60ms to serve a load~\cite{poole2025_architecture, cross2024_gauge_fixed_surgery}.
    So, the system must distribute logical EPR pairs at a rate of a few hundred
    Hertz.
    After accounting for the requirements of entanglement distillation and application
    memory bandwidth demands, we find that a peak physical EPR distribution rate of 652.4Hz provides
    adequate performance.
    So, DA-FTQCs do not require extremely high EPR distribution rates.
    \textit{Second}, both the U.S. government and quantum industry are
    dedicated to funding research in transduction, especially microwave-to-optical
    transduction~\cite{ibm_cisco_quantum_network_2025,ibm_cisco_transduction_rfp_2026,darpa_harq_2025}.
    For these two reasons, we believe that realizing transducers capable of
    realizing DA-FTQCs will be possible within the next several years.

\subsection{Challenge: Memory Access Latency}
    In a monolithic FTQC where the compute and memory subsystems are implemented
    using the same hardware platform, memory accesses do not bottleneck program
    execution as memory access latency is rather small.
    However, in a DA-FTQC, a load will take tens of thousands of
    compute cycles as the slower memory subsystem must perform surgery operations to
    teleport a program qubit to the compute subsystem.
    As shown in Figure~\ref{fig:mono_vs_disagg}, high memory access latency
    causes DA-FTQCs to be $13.4\times$ slower than an \textit{idealized FTQC
    with both high speed and high capacity}.
    These slowdowns limit the efficacy of DA-FTQCs.

\subsection{Goal}
    The goal of this paper is to mitigate the impact of memory latency on DA-FTQC performance.
    We study how compiler optimizations can reduce the slowdowns caused
    by high memory access latency.

\section{Evaluation Methodology}
    We perform our evaluations using the open-source
    \textit{Quicksilver}
    compiler and simulator (available at \url{https://github.com/suhaskvittal/quicksilver}).
    In this section, we describe the salient details of
    Quicksilver's compiler and simulator as well as the
    evaluated workloads.

\subsection{Compiler Infrastructure}
    Our compiler supports all features of OpenQASM 2.0~\cite{cross2017_oq2} and
    targets an instruction set containing Clifford+$T$ operations and memory
    operations.
    During compilation, our compiler first synthesizes all gates to Clifford
    gates, rotation gates, or Toffoli gates.
    It synthesizes rotation gates using Gridsynth~\cite{ross2014_gridsynth, gscpp} and optimizes
    the sequence further using gate coalescing~\cite{wang2024_optimizing_ftqc}.
    We optimize the final schedule using gate cancellation.
    Our baseline memory access scheduler is the greedy scheduler first proposed
    in qSIEVE~\cite{viszlai2026_qsieve}, which has also appeared in a
    similar form in HetEC and LSQCA~\cite{stein2025_hetec, kobori2025_lsqca}.
    We refer to this scheduling algorithm as \textit{Earliest Instruction First
    (EIF)}.

\subsection{Simulation Infrastructure}
    \begin{table}[!t]
        \begin{center}
            \footnotesize
            \caption{Baseline Configuration (DA-FTQC)}
            \vspace{-0.1in}
            \label{tab:baseline_config}
            \begin{tabular}{|c|c|}
                \hline
                
                \multicolumn{2}{|c|}{\textbf{Compute Subsystem}}\\
                \hline
                \hline
                Capacity & 16 Program Qubits ($d = 27$) \\
                Syndrome Extraction Cycle & $1.2\mu$s~\cite{google2024_distance7_sc} \\
                Logical Error Rate per Cycle & $10^{-12}$ \\
                Physical Qubit Count & 37.6k qubits (incl. routing) \\
                \hline
                \hline

                \multicolumn{2}{|c|}{\textbf{Memory Subsystem}}\\
                \hline
                \hline
                Capacity per Block & 12 ($[[576, 12, 24]]$) \\
                Block Overhead & 1.2k physical qubits \\
                Adapter Overhead & 500 physical qubits \\
                Syndrome Extraction Cycle & 1.25ms~\cite{poole2025_architecture} \\
                Block Error Rate per Cycle & $10^{-12}$ \\
                Physical Qubit Count & dependent on program size \\
                \hline
                \hline

                \multicolumn{2}{|c|}{\textbf{Magic State Production}}\\
                \hline
                \hline
                First-Level & $d = 3$ cultivation, 52 units~\cite{gidney2024_cultivation} \\
                Second-Level & 15-to-1 distillation, 4 units~\cite{litinski2019_msd} \\
                Physical Qubit Count & 136k qubits \\
                Max Production Rate & 55.6kHz \\
                $T$ Infidelity & $10^{-12}$ \\
                \hline 
                \hline

                \multicolumn{2}{|c|}{\textbf{Entanglement Distillation}}\\
                \hline
                \hline
                First-Level & $[[4,2,2]]$, 4 units~\cite{pattison2025_constant_rate_distillation} \\
                Second-Level & $[[27,18,4]]$, 2 units~\cite{pattison2025_constant_rate_distillation} \\
                Physical Qubit Count & 95k qubits \\
                Max L. EPR Production Rate & 218.4Hz \\
                Peak P. EPR Distribution Rate & 652.4Hz \\
                Logical EPR Pair Infidelity & $10^{-11}$ \\
                \hline
            \end{tabular}
        \end{center}
    \end{table}

    We use the binaries generated by our compiler to drive a cycle-level
    simulator modeling an FTQC.
    Our simulator models the compute subsystem, memory subsystem, magic state production,
    and entanglement distillation in detail.
    Our simulator models routing contention within
    the compute subsystem.
    It also models QLDPC code surgery using gauge-fixed 
    surgery~\cite{cross2024_gauge_fixed_surgery,
                  yoder2025_tour_de_gross}.
    Table~\ref{tab:baseline_config} describes the high-level configuration of the
    evaluated DA-FTQC system.
    The idealized baseline uses a similar configuration to a DA-FTQC with a $1000\times$
    faster memory subsystem, no entanglement distillation, and perfect memory
    fidelity for the application-fidelity comparison.
    Conceptually, the idealized baseline is reflective of an FTQC where
    both the compute and memory subsystems are implemented using superconducting
    qubits.
    Each code block in the memory subsystem is a $[[576,12,24]]$ bivariate
    bicycle code whose code parameters are extrapolated from smaller codes within the same code
    family~\cite{bravyi2023_gross_codes, viszlai2026_qsieve}.

\subsection{Evaluated Workloads}
    We perform our evaluations using representative regions
    from five applications.
    Two of these benchmarks are algorithmic workloads (Shor's~\cite{shor1999_polynomial, beauregard2002_shor} and Grover's~\cite{grover1996_algorithm}).
    The remaining three benchmarks are quantum chemistry workloads that perform
    ground state estimation using molecular Hamiltonians from Hamlib~\cite{sawaya2024_hamlib}.
    Table~\ref{tab:workloads} lists the evaluated benchmarks.
    We list the program qubit counts, number of total instructions,
    percentage of $T$ gates (T\%), 
    percentage of memory accesses (M\%) in the EIF-compiled program.
    We also list the workload's slowdown on a DA-FTQC with EIF relative to
    an idealized FTQC.
    All evaluations simulate each workload for 100M compute instructions.
    We measure performance using \textit{Kilo-Instructions Per Second (KIPS)}.

    \begin{table}[!htb]
        \begin{center}
            \footnotesize
            \vspace{-0.15in}
            \caption{Evaluated Benchmarks}
            \vspace{-0.1in}
            \label{tab:workloads}
            \begin{tabular}{|c||c|c|c|c|c|}
                \hline
                Workload & Qubits & Total Inst. & T\% & M\% & SD \\
                \hline \hline

                beau\_rsa256    & 514 & 662M & 95.1\% & 0.4\% & $2.7\times$ \\
                grover\_3sat    & 1710 & 520M & 94.0\% & 1.6\% & $9.0\times$ \\

                \hline

                chromium        & 121 & 510M & 87.8\% & 7.6\% & $63.8\times$ \\
                ethylene        & 241 & 532M & 94.9\% & 2.1\% & $17.3\times$ \\
                hc3h2cn         & 289 & 509M & 95.3\% & 2.1\% & $16.4\times$ \\

                \hline

            \end{tabular}
        \end{center}
        \vspace{-0.15in}
    \end{table}

\subsection{Application Fidelity}
    We compute the fidelity of an application by estimating the fidelity
    of each FTQC component.
    As we evaluate a 100M instruction representative region from a 
    larger program, we scale all statistics, such as number of cycles, to
    the total instructions in a program, which is listed in Table~\ref{tab:workloads}.

    The fidelity of the compute subsystem is generally determined by the number of
    $T$ gates and the number of cycles each logical qubit must survive for.
    Note that lattice surgery operations generally have logical error rates comparable
    or lower than that of a memory experiment~\cite{gidney2022_stability_experiments,
                                                    harper2025_surgery_vs_stability}.
    Like prior work, we assume that any errors caused by lattice surgery operations
    are negligible~\cite{stein2025_hetec, 
                         gidney2021_rsa_factorization, 
                         gidney2025_rsa_factorization,
                         litinski2019_game_of_surface_codes}.
    The fidelity of the compute subsystem thus depends on 
    (1)~the logical error rate of a surface code patch ($\varepsilon_{m}$), 
    (2)~the number of surface code error correction cycles ($C$), 
    (3)~the number of surface code patches ($N$),
    (4)~the infidelity of a magic state ($\varepsilon_{T}$), and 
    (5)~the number of magic states consumed ($T$).
    Equation~\eqref{eqn:compute_fidelity} shows the expression for compute
    fidelity, or $F_{compute}$.
    \begin{equation}
        \label{eqn:compute_fidelity}
        F_{compute} = (1-\varepsilon_{m})^{N \times C}(1 - \varepsilon_{T})^{T}
    \end{equation}
    The fidelity calculation for the memory subsystem is similar, but the infidelity 
    of code surgery and shift automorphisms are rather 
    high~\cite{stein2025_hetec, yoder2025_tour_de_gross, cross2024_gauge_fixed_surgery}.
    So, the fidelity of the memory subsystem depends on
    (1)~the block error rate of a BB code block ($\varepsilon_{m}$),
    (2)~the number of BB code error correction cycles ($C$),
    (3)~the number of BB code blocks ($N$),
    (4)~the error rate of a code surgery operation ($\varepsilon_{S} \approx 100\varepsilon_{m}$~\cite{cross2024_gauge_fixed_surgery, yoder2025_tour_de_gross}),
    (5)~the number of surgery operations ($S$),
    (6)~the error rate of a shift automorphism ($\varepsilon_{A} \approx 10\varepsilon_{m}$~\cite{cross2024_gauge_fixed_surgery, yoder2025_tour_de_gross}), and
    (7)~the number of shift automorphisms ($A$).
    Equation~\eqref{eqn:memory_fidelity} shows how the fidelity of the memory subsystem,
    $F_{memory}$, is calculated.
    \begin{equation}
        \label{eqn:memory_fidelity}
        F_{memory} = (1 - \varepsilon_{m})^{N \times C} (1 - \varepsilon_{S})^{S} (1 - \varepsilon_{A})^{A}
    \end{equation}
    Finally, as DA-FTQCs use entanglement distillation, errors can occur due to
    teleporting program qubits.
    Given the number of teleportations ($N$, which is equal to the number
    of loads and stores) and the infidelity of each logical EPR pair ($\varepsilon_{epr}$),
    the fidelity of the entanglement distillation is: $F_{ed} = (1-\varepsilon_{epr})^N$.
    The fidelity of the entire application can thus be estimated to be the product of $F_{compute}$,
    $F_{memory}$, and $F_{ed}$.

\section{Memory Access Scheduling}
    During instruction scheduling, the compiler will schedule as many compute operations
    (e.g., $CX$ gates) as possible only using qubits within the compute subsystem.
    An instruction is only schedulable if all of its operands reside in the compute
    subsystem.
    Once no more instructions are schedulable, the compiler can only progress by 
    loading program qubits currently present in the memory subsystem.
    Thus, the compiler will invoke its \textit{memory access scheduler}, which
    analyzes the remaining instructions in the program and inserts load and store
    instructions to modify the contents of the compute subsystem accordingly.
    Each invocation of the memory access scheduler is known as a \textit{scheduling epoch}.
    A scheduling epoch ends once the memory access scheduler commits its load and store
    instructions to the instruction schedule.
    
\begin{figure}[!htb]
        \centering
        \includegraphics[width=0.9\columnwidth]{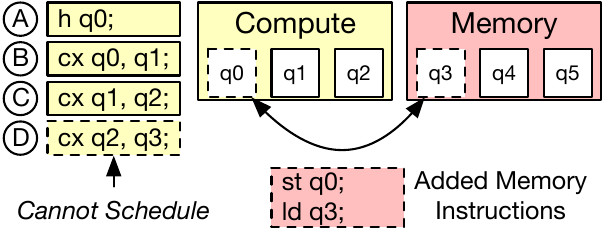}
        \caption{Example of memory access scheduling. 
                The compiler invokes the
                scheduler after \textbf{C} since
                one of \textbf{D}'s qubits ($q3$) is not in the
                compute subsystem, so it must be loaded.}
        \label{fig:mas}
    \end{figure}

    Figure~\ref{fig:mas} provides a basic example of memory access scheduling.
    As shown, the compiler has scheduled instructions \circled{A} through \circled{C}
    on the compute subsystem's program qubits.
    However, it cannot schedule \circled{D} (\textit{cx q2, q3}) as $q3$
    is present in the memory subsystem, not the compute subsystem.
    So, the compiler invokes the memory access scheduler which loads $q3$ and stores
    $q0$.
    Now that $q3$ is in the compute subsystem,
    the compiler can schedule \circled{D}.

\subsection{Metrics for Memory Access Scheduling}
    We discuss two metrics to characterize a compiler's instruction schedule:
    \textit{compute intensity} and \textit{memory-level parallelism}.
    Compute intensity is the ratio between the amount of computation to the amount of memory accesses.
    Compute intensity is analogous to the arithmetic intensity metric used to
    characterize classical processors.
    A higher compute intensity is better as this indicates the FTQC spends less time
    fetching qubits from memory.

    However, compute intensity by itself is insufficient to predict program performance.
    During each memory access phase, the DA-FTQC will wait on memory for tens of thousands
    of cycles.
    Hence, during this stall period, performing multiple concurrent accesses instead of a single
    isolated access is more efficient and can help amortize memory-related stalls.
    This is the concept of maximizing memory-level parallelism, or the number of
    concurrent memory accesses.
    Memory-level parallelism is traditionally used to quantify the amount of outstanding
    memory accesses an out-of-order processor can manage at once~\cite{qureshi2006_mlp_aware_cache_repl}.
    Higher memory-level parallelism generally improves program performance, although the
    amount of available memory bandwidth limits speedup.
    
    Compute intensity and memory-level parallelism are orthogonal metrics, so there is no
    objective way to quantify the ``goodness" of a potential scheduling decision.
    This is the fundamental challenge in memory access scheduling.

\subsection{Earliest Instruction First (EIF)}
    Prior works use a policy we refer to 
    as \textit{Earliest Instruction First (EIF)}~\cite{viszlai2026_qsieve, stein2025_hetec}.
    During each scheduling epoch, EIF first aggregates all instructions whose dependencies
    have already been scheduled.
    These are the oldest unscheduled instructions in the program.
    From these instructions, EIF selects the instruction which requires the fewest
    loads to schedule and inserts memory accesses accordingly.
    If two instructions require the same loads, EIF breaks ties by selecting the instruction
    which operates on any qubits already present within the compute subsystem.
    EIF repeats this process until all instructions have been exhausted, or until all
    qubits within the compute subsystem are used by some schedulable instruction.
    Note that EIF does not use any lookahead to assess the impact of its
    scheduling decisions on future instructions.

\begin{figure}[!t]
        \centering
        \includegraphics[width=\columnwidth]{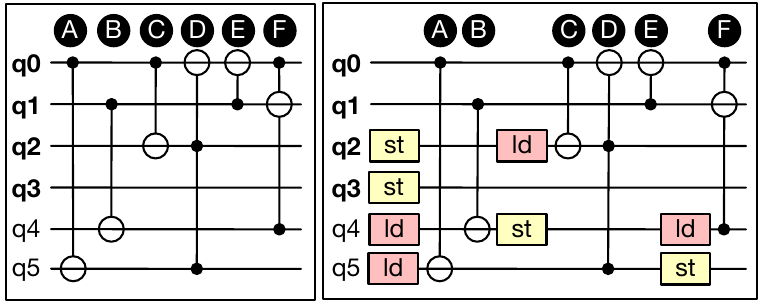}
        \vspace{-0.15in}
        \caption{Example of EIF scheduling decisions on part of a 6-qubit adder circuit.
                    The left circuit is the original, un-compiled circuit.
                    The right circuit shows the \textit{ld} and \textit{st} instructions
                    inserted by EIF. 
                    Note that $q0$ through $q3$ (bolded) are originally
                    in the compute subsystem.}
        \vspace{-0.15in}
        \label{fig:eif_example}
    \end{figure}

    Figure~\ref{fig:eif_example} shows an example of EIF scheduling for a 6-qubit example
    from an adder circuit.
    Initially, the compute subsystem contains $q0$, $q1$, $q2$, and $q3$.
    The next schedulable instructions are \bcircled{A} (\textit{cx q0, q5})
    and \bcircled{B} (\textit{cx q1, q4}).
    Both \bcircled{A} and \bcircled{B} require loads.
    So, EIF loads $q4$ and $q5$ and stores $q2$ and $q3$.
    Then, the compiler can schedule \bcircled{A} and \bcircled{B}.
    The next schedulable instruction is \bcircled{C} (\textit{cx q0, q2}),
    so EIF loads $q2$ and stores $q4$.
    The next instruction is \bcircled{D} (\textit{ccx {q5, q2, q0}}), but as all
    qubits are in the compute subsystem, no memory accesses are necessary.
    For \bcircled{E} (\textit{cx q1, q0}), EIF also does nothing.
    Finally, for \bcircled{F} (\textit{ccx q0, q4, q1}), EIF loads $q4$ and stores $q5$.
    In total, EIF required 4 loads to compile this example.

\subsection{Limitations of EIF}
    In the example shown in Figure~\ref{fig:eif_example}, we observe that EIF's decisions
    in the first scheduling epoch (for \bcircled{A} and \bcircled{B}) are suboptimal.
    Observe that the load to $q4$ is only used for \bcircled{B}, but $q4$ is only
    used again for \bcircled{F}, which can only be scheduled much later.
    EIF must store $q4$ to load in $q2$ for \bcircled{C}.
    Instead, EIF should delay the load of $q4$ (and thus delay \bcircled{B})
    as $q4$ is not used much by future instructions.
    As only \bcircled{E} depends on \bcircled{B},
    delaying \bcircled{B} does not stall instructions \bcircled{C} or \bcircled{D}.

\begin{figure}[!htb]
        \centering
        \vspace{-0.1in}
        \includegraphics[width=\columnwidth]{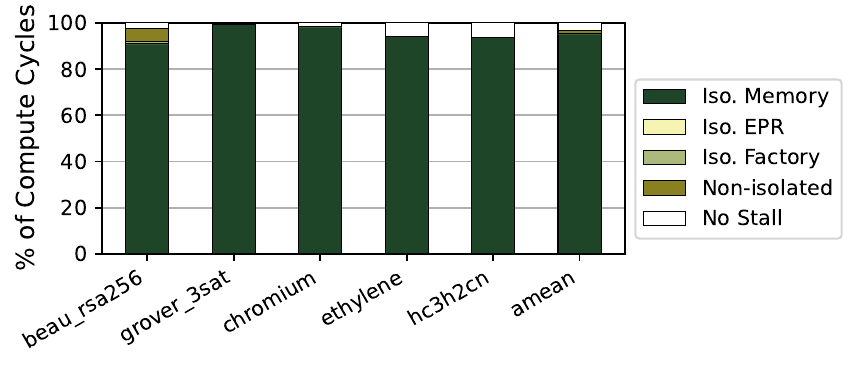}
        \vspace{-0.25in}
        \caption{Breakdown of stalls in EIF-compiled programs.
                 On average, isolated memory contention stalls 95.4\% of cycles.
                 Other sources of stalls (isolated EPR, isolated factory, and non-isolated
                 stalls) constitute 1.4\% of cycles.
                 3.2\% of cycles are not stalled.}
        \vspace{-0.1in}
        \label{fig:eif_stall_breakdown}
    \end{figure}

    On average, EIF's compute intensity is 128.1, which is rather low as memory access latency
    in a DA-FTQC is tens of thousands of cycles.
    Concurrently, its memory-level parallelism is 3.7, so it cannot effectively amortize memory
    access latency.
    Figure~\ref{fig:eif_stall_breakdown} further shows the break-down of stalls during the
    execution of each evaluated workload.
    On average, 95.4\% of cycles are isolated memory-related stalls.
    Other sources of stalls constitute 1.4\% of cycles.
    Only 3.2\% of cycles have no stalls at all.

\begin{figure*}[!htb]
    \centering
    \includegraphics[width=\textwidth]{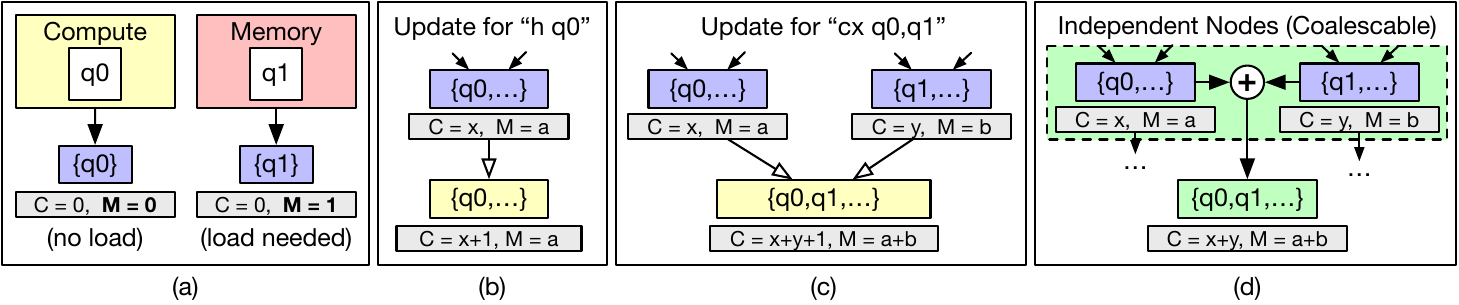}
    \caption{\textbf{(a)}~CST initialization procedure.
                        Qubits in the compute subsystem are initialized with $M = 0$ (load not required),
                        and qubits in the memory subsystem are initialized with $M = 1$ (load required).
            \textbf{(b)}~HINT reads a single-qubit instruction (\textit{h q0}).
                        Then, it finds the highest node containing $q0$, and increments its
                        $C$ value by one.
            \textbf{(c)}~HINT reads a two-qubit instruction (\textit{cx q0, q1}).
                        It finds the highest nodes containing $q0$ and $q1$.
                        Then, it creates a parent node that merges the contents of these two nodes.
            \textbf{(d)}~After building the CST, HINT will coalesce independent, or disjoint,
                        CST nodes to identify decisions with high MLP.
                        These decisions are evaluated using the MCI metric in Equation~\eqref{eqn:mci}.
                }
    \vspace{-0.1in}
    \label{fig:cst_example}
\end{figure*}

\vspace{0.05in}\noindent
\textbf{EIF-LA: Can Lookahead Help EIF?}
    Arguably, EIF's suboptimal greedy decisions can be mitigated using lookahead strategies during
    memory access scheduling.
    To this end, we develop an extension of EIF, \textit{EIF-LA (EIF with Lookahead)}, and study
    its performance.
    EIF-LA's lookahead policy evicts the furthest used qubit within a lookahead window.
    Our studies find that EIF-LA improves EIF's compute intensity from 128.1 to 582.9.
    However, EIF-LA does \textit{not} improve memory-level parallelism, so memory-related
    stalls remain high.
    Our studies find that EIF-LA incurs a slowdown of $4.3\times$ on a DA-FTQC, which is
    still rather substantial.


\section{HINT: Design}
    In this section, we propose the \textit{High-Intensity (HINT)} memory access scheduler.
    During each scheduling epoch, HINT builds the CST using the steps shown in Figure~\ref{fig:cst_example}(a)-(c).
    Each CST node is a potential scheduling decision.
    After the CST is built, HINT produces additional decisions with high MLP by coalescing disjoint
    nodes, as shown in Figure~\ref{fig:cst_example}(d).
    HINT's final decision is selected from the CST nodes and coalesced decisions.
    In the subsequent sections, we describe HINT's operation in detail.

\ignore{
    EIF's poor compute intensity is arguably because 
    it examines a limited window of instructions
    when scheduling memory accesses: it is \textit{too greedy}.
}

    \subsection{Structure of the Compute Set Tree}
        Each CST node contains three fields.
        First, it contains a set of program qubits $Q$.
        Second, it contains the amount of compute instructions executable by program qubits only
        within $Q$ ($C$).
        Third, it contains the amount of loads required to move qubits from the memory subsystem
        into the compute subsystem ($M$).
        Hence, $C/M$ corresponds to the compute intensity of the node.
        For brevity, for a node $x$, we use $Q(x)$, $C(x)$, and $M(x)$ to refer to each of its fields.
        A node can also be \textit{frozen}, which indicates that it can no longer receive any modifications
        nor a parent.
        HINT will freeze nodes to ensure the CST only has valid scheduling decisions.

    \subsection{Stage 1: Building the Compute Set Tree}
        At the start of the scheduling epoch, HINT initializes the CST to have a single node for each of
        the program qubits, as shown in Figure~\ref{fig:cst_example}(a).
        If a program qubit is not in the compute subsystem, then its node's $M$ value is set to $1$ since a
        load is required.
        After initializing the CST, HINT goes through the next 256 layers of pending compute instructions.
        For each scanned compute instruction, HINT updates the CST.
        The specific update depends on the instruction type.

        \vspace{0.05in} \noindent
        \textbf{Single-Qubit Instructions:}
            If HINT reads a single-qubit instruction on a qubit $q$, then HINT finds the
            highest node $x$ in the CST such that $q$ is in $Q(x)$.
            If $x$ is not frozen, then HINT increments $C(x)$ by one.
            Figure~\ref{fig:cst_example}(b) shows how HINT updates a CST node for
            the instruction \textit{h q0}.

        \vspace{0.05in} \noindent
        \textbf{Multi-Qubit Instructions:}
            If HINT reads a multi-qubit instruction operating on qubits $q_1, ..., q_n$,
            then HINT finds all highest nodes $x_1, ..., x_k$ for each qubit $q_1, ..., q_n$.
            Note that $k \leq n$ since multiple qubits may share the same node.
            If any of $x_1, ..., x_k$ are frozen, they are now all frozen.
            Otherwise, HINT creates a new node $y$:
            \begin{itemize}
                \item $Q(y) = \bigcup_{i=1}^{i=k}Q(x_i)$
                \item $C(y) = 1+\sum_{i=1}^{i=k} C(x_i)$
                \item $M(y) = \sum_{i=1}^{i=k} M(x_i)$
            \end{itemize}
            Now, HINT checks if $|Q(y)|$ exceeds the capacity of the compute
            subsystem.
            If so, then $y$ is not a valid scheduling decision, so $x_1, ..., x_k$
            become frozen.
            Else, $y$ is added as the parent of $x_1, ..., x_k$ and 
            is now the highest node containing $q_1, ..., q_n$.
            Figure~\ref{fig:cst_example}(c) shows how HINT updates the CST for the instruction
            \textit{cx q0, q1}.

    \subsection{Stage 2: Coalescing CST Nodes}
        The CST nodes with the highest compute intensity may not have the highest memory-level
        parallelism.
        We can improve the memory-level parallelism of each CST node by pairing, or coalescing,
        nodes with disjoint program qubit sets ($Q$), as shown in Figure~\ref{fig:cst_example}(d).
        As each node operates on a different set of program qubits, not only will each node's memory-related
        stalls overlap (higher memory-level parallelism), each node's computation will also execute
        in parallel.
        We refer to decisions formed this way as \textit{coalesced decisions}.

        However, using compute intensity to score a coalesced decision is insufficient as it 
        will always have a lower compute intensity than one of the CST nodes used to form it.
        This occurs as compute intensity does not distinguish serial or parallel memory accesses, 
        so it cannot capture MLP's latency-hiding benefits.
        Thus, we develop the \textit{MLP-adjusted Compute Intensity (MCI)} metric 
        to score a pair of nodes $x$ and $y$, as described in Equation~\eqref{eqn:mci}.
        The main difference between CI and MCI is that the denominator takes the maximum
        of $M(x)$ and $M(y)$ rather than their sum.
        Taking the maximum captures the fact that memory accesses for $x$ and $y$ will occur in parallel,
        so the exposed memory access latency depends on which of $x$ and $y$ have more accesses.
        \begin{equation}
            \label{eqn:mci}
            MCI(x, y) = \frac{C(x) + C(y)}{\max(M(x), M(y))}
        \end{equation}

        Now, we explain how HINT produces coalesced decisions.
        For each node $x$, HINT searches for a disjoint node $y$ such that
        $Q(x) \cup Q(y)$ does not exceed the capacity of the compute subsystem
        and $MCI(x, y)$ is maximized.
        HINT does not consider trivial nodes ($|Q(y)| = 1$) during
        this procedure.

    \subsection{Final Scheduling Decision}
        After pairing CST nodes, HINT identifies the CST node ($a^*$) with the highest
        compute intensity ($CI = C/M$) and the pair of nodes ($b^*$) with
        the highest $MCI$.
        If $CI(a^*) \geq MCI(b^*)$, HINT chooses $a^*$.
        Otherwise, it chooses $b^*$.

        Let $x^*$ be the final decision.
        Then, for each $q$ in $Q(x^*)$ not already in the compute subsystem,
        HINT must select a \textit{victim} qubit $v$ to store into the memory
        subsystem (as the memory hierarchy is exclusive).
        Any $q$ \textit{not} in $Q(x^*$) resident in the compute subsystem is a potential
        victim.
        HINT selects $v$ such that $v$ interacts the least with qubits in $Q(x^*)$.
        Once HINT determines each $(q,v)$ pair, HINT inserts loads for each $q$
        and stores for each $v$.
\ignore{
        After building the CST, HINT finds the CST node ($X$) 
        with the largest compute intensity (ratio of $C$ to $M$).
        For each qubit $q$ in $Q(X)$ that is not already in the compute
        subsystem, HINT must identify a \textit{victim} qubit $v$ to
        store into the memory subsystem (as the memory hierarchy is exclusive).
        If a qubit is not in $Q(X)$ but is in the compute subsystem,
        then it is a potential victim.
        HINT selects the victim $v$ such that $v$ has the least interaction
        with the incoming qubits $Q(X)$.
        Once each $(q,v)$ pair is determined, HINT inserts loads for each $q$
        and stores for each $v$.
}

    \subsection{HINT: Example}
\begin{figure}[!htb]
            \centering 
            \includegraphics[width=\columnwidth]{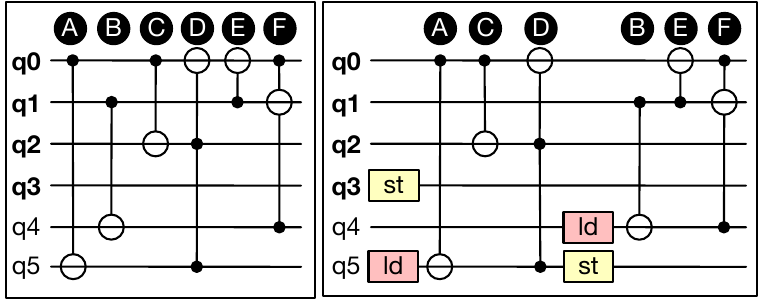}
            \caption{Example of HINT's scheduling decisions for part of a 6-qubit adder circuit.
                       The left circuit is the original, uncompiled circuit.
                       The right circuit shows the \textit{ld} and \textit{st} 
                       instructions inserted by HINT.}
            \label{fig:hint_example}
        \end{figure}

        Figure~\ref{fig:hint_example} shows an example of HINT's scheduling
        decisions on the same 6-qubit adder example used to illustrate
        EIF's scheduling decisions from Figure~\ref{fig:eif_example}.
        HINT only makes decisions in two scheduling epochs.
        In the first scheduling epoch, HINT stores $q3$ and loads $q5$.
        In the second, HINT stores $q5$ and loads $q4$.
        We explain HINT's decisions in both scheduling epochs in
        this section.
        For simplicity, this example does not coalesce nodes.

        \begin{figure}[!htb]
            \centering
            \includegraphics[width=\columnwidth]{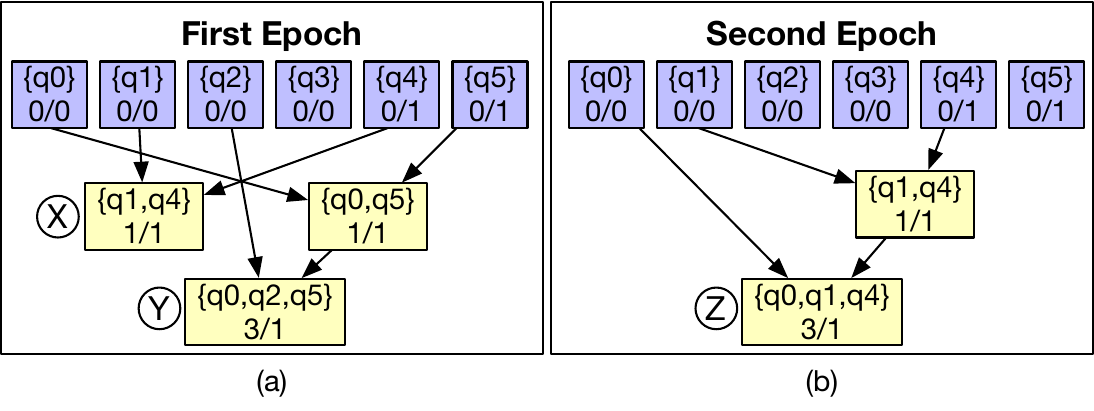}
            \caption{CSTs for the scheduling epochs in Figure~\ref{fig:hint_example}.
                    The CST is inverted in both subfigures, so the top of the figure
                    corresponds to the leaves of the CST.
                    \textbf{(a)}~CST for the first scheduling epoch.
                                Node \textbf{X} corresponds to EIF's decision
                                for the same epoch.
                                HINT selects node \textbf{Y} for scheduling
                                as it has the highest compute intensity.
                    \textbf{(b)}~CST for the second scheduling epoch.
                                HINT selects node \textbf{Z} for scheduling
                                as it has the highest compute intensity.}
            \label{fig:hint_epoch}
        \end{figure}

        \vspace{0.05in} \noindent
        \textbf{First Scheduling Epoch:}
        The CST for the first scheduling epoch is shown in 
        Figure~\ref{fig:hint_epoch}(a).
        HINT builds the CST using all compute instructions 
        (except \bcircled{E}
        and \bcircled{F} which freeze the CST)
        in the
        program and finds that node \circled{Y}, which contains
        $q0$, $q2$, and $q5$, has the highest compute intensity (3).
        As $q0$ and $q2$ are already in the compute subsystem, only
        $q5$ must be loaded, so $q3$ is stored.

        \vspace{0.05in} 
        \noindent
        \textbf{Second Scheduling Epoch:}
        Figure~\ref{fig:hint_epoch}(b) shows the CST for the second
        scheduling epoch.
        In this CST, HINT finds that node \circled{Z}, which contains
        $q0$, $q1$, and $q4$, has the highest compute intensity.
        As $q0$ and $q1$ were already in the compute subsystem,
        only $q4$ is loaded, and $q5$ is stored as the victim.

        \vspace{0.05in} \noindent
        \textbf{Comparison with EIF:}
        As EIF does not inform its scheduling decisions using
        future instructions, it schedules a load to $q4$ earlier.
        Node \circled{X} from Figure~\ref{fig:hint_epoch}(a) 
        corresponds to EIF's decision to load $q4$.
        As shown, this decision results in a sub-optimal compute
        intensity ($1$).
        For this example, EIF inserts 4 loads during compilation.
        In contrast, HINT only inserts 2 loads as it weighs
        future instructions during scheduling and optimizes
        for compute intensity.

\subsection{HINT: Complexity Analysis}
\noindent
    In this section, we analyze the time complexity of HINT.

    \vspace{0.05in}\noindent
    \textbf{Constructing the CST:}
        Let $L$ be the lookahead depth of HINT, and let the input quantum program have $N$
        qubits.
        Then, as each DAG layer has at most $N$ instructions, HINT will process at most
        $NL$ instructions when building the CST.
        Now, we consider the complexity of updating the CST for each instruction.
        For each qubit operand $q$ in an instruction, HINT must find the highest node
        in the CST containing $q$.
        We implement this operation using a lookup table (one entry per qubit), so this costs $O(1)$.
        Also, as instructions operate on a bounded amount of qubits in our ISA (at most three due to
        Toffoli gates), each CST update is an $O(1)$ operation.
        In total, CST construction has complexity $O(NL)$.

    \vspace{0.05in}\noindent
    \textbf{Coalescing CST Nodes:}
        Let $K$ be the capacity of the compute subsystem. 
        Without loss of generality, consider a CST node $x$.
        Then, during coalescing, HINT will search for a node $y$ such that $|Q(x)| + |Q(y)| \leq K$.
        We now count the number of such nodes $y$.
        Let $m = |Q(y)|$.
        As nodes of a given size are disjoint, there are at most $N/m$ nodes with $|Q| = m$.
        We can bound the total number of evaluated nodes $y$ with the sum $N/2 + N/3 + \cdots + N/K$
        which asymptotically reduces to $O(N\lg(K))$.
        Finally, as the number of nodes in the CST is $O(N)$, coalescing has complexity $O(N^2\lg(K))$.
        
    \vspace{0.05in}\noindent
    \textbf{Overall Complexity:}
        The final step of HINT is selecting a decision between $a^*$ and $b^*$, which is $O(1)$ as we can compute
        these two options during CST construction and coalescing, respectively.
        So, HINT's overall complexity (per scheduling epoch) is $O(NL + N^2\lg(K))$.

\section{Results}
In this section, we compare the performance of EIF and HINT.
We also compare against \textit{EIF with Lookahead (EIF-LA)}, which uses the same
lookahead depth as HINT (256 layers) and evicts the qubit whose next
use is furthest away.

\subsection{Impact on Instruction Throughput}
\begin{figure}[!htb]
        \centering
        \includegraphics[width=\columnwidth]{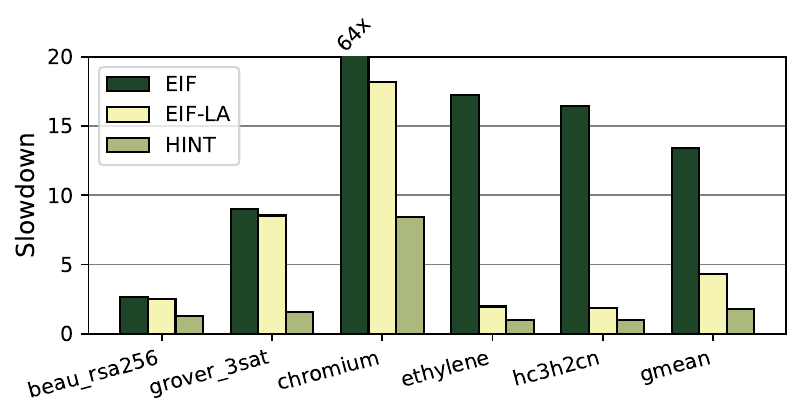}
        \caption{Slowdowns of a DA-FTQC with EIF, EIF-LA, and HINT relative to
                an idealized FTQC.
                Lower is better.
                EIF and EIF-LA have slowdowns of $13.4\times$ and $4.3\times$, respectively.
                HINT reduces slowdown to $1.8\times$.}
        \label{fig:hint_slowdowns}
    \end{figure}

    Figure~\ref{fig:hint_slowdowns} shows the slowdowns of a DA-FTQC with EIF, EIF-LA, 
    and HINT relative to an idealized FTQC with both high speed and high capacity.
    EIF incurs a $13.4\times$ slowdown.
    EIF-LA incurs a $4.3\times$ slowdown.
    HINT reduces the slowdown of a DA-FTQC to $1.8\times$.

\ignore{
    \begin{figure}[!htb]
        \centering
        \includegraphics[width=\columnwidth]{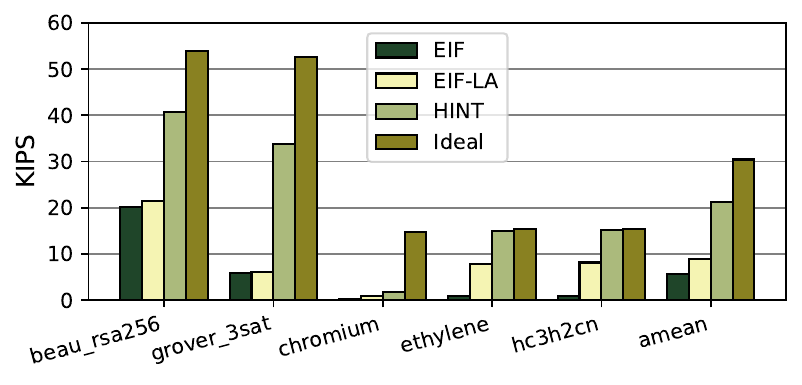}
        \caption{Instruction throughput of a DA-FTQC with EIF, HINT, EIF-LA
                and the idealized baseline.
                Higher is better.  
                On average, EIF, EIF-LA, HINT, and ideal have mean instruction throughputs
                of 5.6, 8.9, 21.3, and 30.4 KIPS.}
        \label{fig:hint_slowdown_raw}
    \end{figure}
}

    HINT outperforms EIF and EIF-LA as it has superior compute intensity and MLP.
    Table~\ref{tab:ci_and_mlp_all} shows the CI and MLP of EIF, EIF-LA, and HINT for
    all evaluated programs.
    On average, EIF, EIF-LA, and HINT have compute intensities of 128.1, 582.9, and 948.1, respectively.
    So, HINT improves compute intensity by $7.4\times$ and $1.6\times$, respectively.
    EIF, EIF-LA, and HINT also have average MLP of 3.7, 3.6, and 8.0.
    HINT improves MLP by $2.2\times$ relative to both versions of EIF.
    The benefits of MLP are most clearly shown for the quantum chemistry
    benchmarks (\texttt{chromium}, \texttt{ethylene}, and \texttt{hc3h2cn}).
    On these benchmarks, EIF-LA has similar, or even superior, compute intensity
    compared to HINT.
    But, as HINT greatly improves MLP, our studies find that HINT improves upon
    EIF-LA by roughly $2\times$ on each of these benchmarks.

    \begin{table}[!htb]
        \centering
        \begin{center}
            \caption{Compute intensity (CI) and Memory-Level Parallelism (MLP)}
            \label{tab:ci_and_mlp_all}
            \footnotesize
\begin{tabular}{|c||c|c|c|c|c|c|}
\hline
\multirow{2}{*}{Benchmark} & \multicolumn{2}{c|}{EIF} & \multicolumn{2}{c|}{EIF-LA} & \multicolumn{2}{c|}{HINT} \\
\cline{2-7}
 & CI & MLP & CI & MLP & CI & MLP \\
\hline
beau\_rsa256 & 387.2 & 7.1 & 425.4 & 6.9 & 1405.3 & 8.3 \\
grover\_3sat & 92.1 & 7.8 & 94.4 & 8.2 & 1008.3 & 11.7 \\
chromium & 19.1 & 1.1 & 60.6 & 1.1 & 49.7 & 5.4 \\
ethylene & 68.9 & 1.1 & 1085.9 & 1.0 & 1074.4 & 7.4 \\
hc3h2cn & 73.1 & 1.1 & 1248.0 & 1.0 & 1203.1 & 7.1 \\
\hline
\hline
Mean & 128.1 & 3.7 & 582.9 & 3.6 & 948.1 & 8.0 \\
\hline
\end{tabular}
        \end{center}
    \end{table}
    
\begin{figure}[!htb]
        \centering
        \includegraphics[width=\columnwidth]{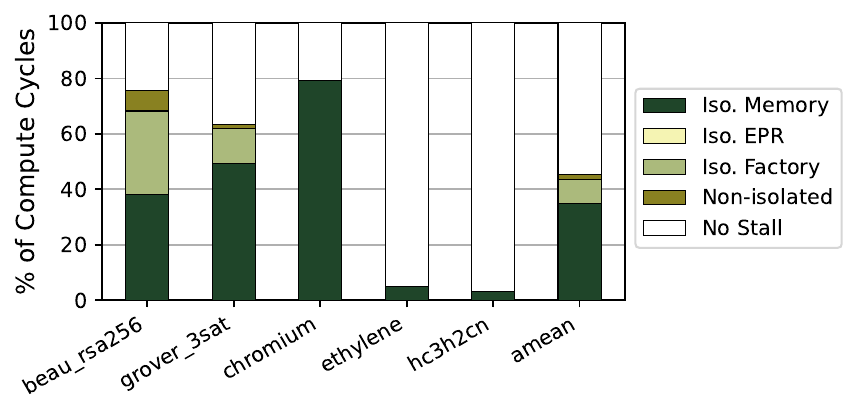}
        \vspace{-0.2in}
        \caption{Breakdown of stalls in HINT-compiled programs.
                 On average, isolated memory contention, insufficient logical EPR production,
                 and insufficient magic state production account for 35.0\%, 0.01\%,
                 8.5\% of cycles, respectively.
                 Non-isolated stalls
                 constitute 1.7\% of cycles.
                 Finally, 54.7\% of cycles are not stalled.}
        \label{fig:hint_stall_breakdown}
    \end{figure}

\newpage
    We further analyze how HINT reduces memory-related and EPR-related stalls
    during program execution.
    Figure~\ref{fig:hint_stall_breakdown} shows the percentage of compute cycles
    with stalls, both isolated and non-isolated.
    Isolated memory-related stalls, logical EPR stalls, and magic-state production
    stalls constitute 35.0\%, 0.01\%, and 8.5\% of cycles, respectively.
    Non-isolated stalls constitute 1.7\% of cycles.
    Finally, 54.7\% of cycles have no stalls at all.

\subsection{Impact of Compute Subsystem Capacity}
    Table~\ref{tab:cs_sensitivity} shows the slowdowns for EIF and HINT 
    for compute subsystem capacities of 8 to 64 program qubits.
    As shown, for subsystem capacities of 8, 16, 32, 48, and 64,
    EIF's slowdowns are $14.8\times$, $13.4\times$, $11.6\times$,
    $10.2\times$, and $8.5\times$, respectively.
    EIF-LA's slowdowns are $6.0\times$, $4.3\times$, $2.4\times$,
    $2.1\times$, and $2.0\times$.
    HINT's slowdowns are $2.8\times$, $1.8\times$, $1.1\times$,
    $1.1\times$, and $1.1\times$.
    As shown, HINT significantly outperforms EIF and EIF-LA for
    all subsystem capacities.
    We also observe that HINT closes more of the performance gap between
    EIF-LA and an idealized FTQC through 48 qubits; at 64 qubits the gap
    closed decreases slightly, from 94.7\% to 92.4\%.

    \begin{table}[!htb]
        \begin{center}
        \caption{Slowdowns for Diff. Compute Subsystem Capacities.}
        \label{tab:cs_sensitivity}
        \footnotesize
        \begin{tabular}{|c||c|c|c|c|c|}
            \hline
            Policy              & 8Q & 16Q & 32Q & 48Q & 64Q \\
            \hline
            \hline
            EIF                 & 14.8x & 13.4x & 11.6x & 10.2x & 8.5x \\
            EIF-LA              & 6.0x & 4.3x & 2.4x & 2.1x & 2.0x \\
            HINT                & 2.8x & 1.8x & 1.1x & 1.1x & 1.1x \\
            \hline
            \hline
            \% of Gap Closed    & 63.4\% & 76.2\% & 91.0\% & 94.7\% & 92.4\% \\
            \hline
        \end{tabular}
        \end{center}
    \end{table}

\subsection{Impact on Application Fidelity}
\begin{figure}[!htb]
        \centering
        \includegraphics[width=\columnwidth]{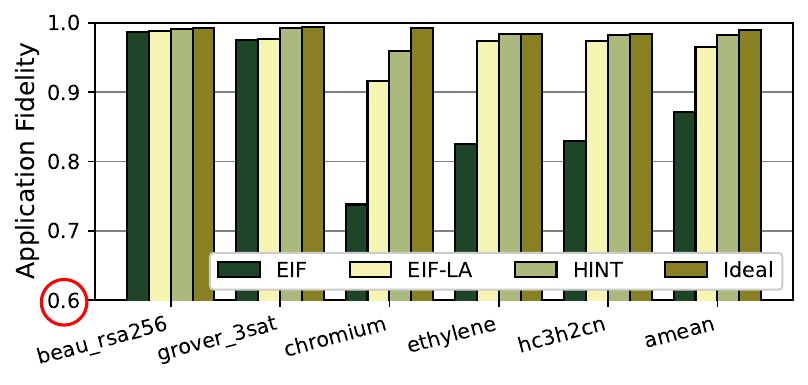}
        \vspace{-0.2in}
        \caption{Application fidelity of EIF, EIF-LA, HINT, and the idealized
                baseline (with perfect memory fidelity).
                Higher is better.
                EIF, EIF-LA, HINT, and ideal have mean fidelities of
                0.871, 0.966, 0.982, and 0.989, respectively.}
        \label{fig:hint_fidelity}
    \end{figure}

    Figure~\ref{fig:hint_fidelity} compares the application fidelity
    of EIF, EIF-LA, HINT, and the idealized baseline, for which we assume
    perfect memory fidelity.
    As shown, the average fidelity of EIF, EIF-LA, HINT, and ideal
    across all applications is 0.871, 0.966, 0.982, and 0.989, respectively.
    Thus, HINT provides fidelity improvement relative to prior work.
    HINT's mean fidelity is within one percentage point of the idealized baseline's.
    Its lowest fidelity is 0.959 on \texttt{chromium}.
    
\subsection{Sensitivity: EPR Production}
    Table~\ref{tab:epr_sensitivity} shows the slowdowns of EIF, EIF-LA, 
    and HINT for
    different entanglement distillation footprints relative to the 
    16-qubit reference DA-FTQC ($1\times$)
    which uses 95k qubits for entanglement distillation.
    As shown, for a budget that is $1\times$, $2\times$, $4\times$, and $8\times$
    relative to the budget of the baseline system, EIF has slowdowns of 
    $13.4\times$, $13.0\times$, $13.0\times$, and $13.0\times$, respectively.
    EIF-LA has slowdowns of $4.3\times$, $4.2\times$,
    $4.2\times$, and $4.2\times$, respectively.
    HINT has slowdowns of $1.8\times$, $1.8\times$, $1.8\times$, and $1.8\times$,
    respectively.
    We also evaluate a ``perfect'' system with no EPR production stalls, on which
    we find that EIF, EIF-LA, and HINT have slowdowns of $13.0\times$, $4.2\times$,
    and $1.8\times$, respectively.
    Notably, HINT with the baseline entanglement distillation footprint ($1\times$)
    outperforms both EIF and EIF-LA with perfect entanglement distillation.
    Doubling the distillation budget improves EIF and EIF-LA slightly, while
    HINT's slowdown changes by less than 1\%. Further increases provide
    negligible improvement.
    Both the rate of entanglement distillation and the rate of memory access
    limit the memory subsystem's bandwidth.
    At higher budgets, memory access latency becomes the only limiting factor.

    \begin{table}[!htb]
        \begin{center}
        \caption{Slowdowns for Different E.D. Budgets}
        \vspace{-0.1in}
        \label{tab:epr_sensitivity}
        \small
        \begin{tabular}{|c||c|c|c|c|c|}
            \hline
            Policy & 1x & 2x & 4x & 8x & Perfect \\
            \hline
            \hline
            EIF                   & 13.4x & 13.0x & 13.0x & 13.0x & 13.0x \\
            EIF-LA                & 4.3x & 4.2x & 4.2x & 4.2x & 4.2x \\
            HINT                  & 1.8x & 1.8x & 1.8x & 1.8x & 1.8x \\
            \hline
        \end{tabular}
        \end{center}
        \vspace{-0.2in}
    \end{table}

\subsection{Sensitivity: Impact of Lookahead Depth}
\label{sec:hint_lookahead_study}
    By default, HINT uses a lookahead depth of 256 DAG layers.
    In this section, we study the tradeoffs for different lookahead depths for HINT
    in terms of compilation latency, compute intensity, and memory-level parallelism.
    We also report results for EIF and EIF-LA for reference. This sensitivity
    experiment uses the baseline 16-qubit compute subsystem.

    \begin{figure}[!htb]
        \centering
        \includegraphics[width=\columnwidth]{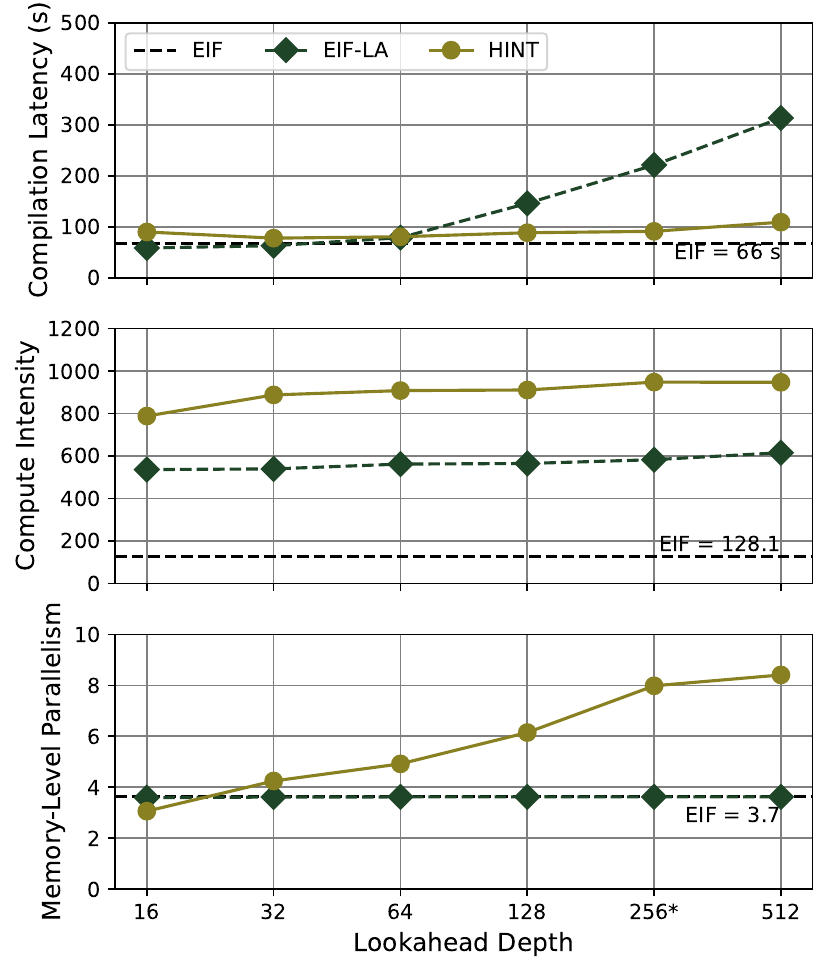}
        \caption{(Top)~Compilation latency of EIF-LA and HINT for different lookahead
                    depths. EIF's mean compilation latency, which is 66.4s, is listed
                    for reference.\\
                 (Middle)~Compute intensity of EIF-LA and HINT for different lookahead
                    depths. EIF's mean compute intensity, which is 128.1, is listed
                    for reference.\\
                 (Bottom)~Memory-level parallelism of EIF-LA and HINT for different
                    lookahead depths; EIF's mean MLP is 3.7.
                    }
        \label{fig:hint_lookahead_study}
    \end{figure}

    \vspace{0.05in}\noindent
    \textbf{Impact on Compilation Latency.}
        Figure~\ref{fig:hint_lookahead_study}(Top) shows the impact of lookahead depth
        on compilation latency.
        HINT's minimum mean compilation latency of 77.6s occurs at a lookahead
        depth of $32$. At lower depths, it requires more scheduling epochs;
        at higher depths, each scheduling epoch becomes more expensive.
        
        At a lookahead depth of 256, which we use in our evaluations, 
        HINT and EIF-LA have mean compilation latencies of 
        91.0s and 221.1s. This is $1.4\times$ slower and $3.3\times$ slower than EIF,
        respectively.
        We believe that HINT's higher compilation latency is acceptable given its
        speedups over EIF.

    \vspace{0.05in}\noindent
    \textbf{Impact on Compute Intensity.}
        Figure~\ref{fig:hint_lookahead_study}(Middle) shows the impact of lookahead depth
        on compute intensity.
        As shown, HINT's compute intensity approaches saturation by a lookahead depth of 256,
        reaching 948.1.
        At the surrounding depths of 128 and 512, compute intensity is 911.1 and 947.2.
        EIF and EIF-LA (depth 256) have compute intensities of 128.1 and 582.9.
        Thus, HINT improves compute intensity by $7.4\times$ and $1.6\times$, respectively.

    \vspace{0.05in}\noindent
    \textbf{Impact on Memory-Level Parallelism.}
        Figure~\ref{fig:hint_lookahead_study}(Bottom) shows the impact of lookahead depth
        on MLP.
        EIF-LA's MLP does not change with lookahead depth as EIF-LA only selects better eviction
        candidates at higher lookahead depths.
        In contrast, HINT's MLP steadily increases with higher lookahead depth.
        At a lookahead depth of 256, HINT has a mean MLP of 8.0.

\section{Related Work}
We compare and contrast our work to prior works that study
the FTQC memory system or heterogeneity.

\subsection{Studies on the FTQC Memory Subsystem}
    To the best of our knowledge, the first work studying the
    performance of FTQCs with separate compute and memory
    subsystems was conducted in \textbf{qSIEVE}~\cite{viszlai2026_qsieve}
    (note that the preprint of qSIEVE first appeared in 2023~\cite{viszlai2023_bb_codes}).
    While qSIEVE primarily studies syndrome extraction schedules
    for BB codes on neutral atom platforms, it also proposed
    the EIF memory access scheduler.
    \textbf{HetEC} studies FTQCs with
    separate compute and memory subsystems on superconducting
    platforms~\cite{stein2025_hetec}. 
    HetEC, to the best of
    our knowledge, uses EIF (or a variant of EIF) to 
    schedule memory accesses.
    Both qSIEVE and HetEC are exploratory
    studies that compare the performance and storage overheads of
    an FTQC with a memory hierarchy against an FTQC that has a very
    large compute subsystem (only surface codes).
    Our paper also studies FTQCs with a memory hierarchy. 
    However, the key difference is that qSIEVE and HetEC
    studied monolithic FTQCs, where memory access latency does
    not limit performance.
    In contrast, we study FTQCs with a disaggregated memory
    hierarchy, where high memory access latencies cause
    slowdowns.

\subsection{Alternative FTQC Memory Architectures}
    Recent work has proposed \textbf{yoked surface codes} as
    an alternative memory architecture to high-rate QLDPC codes~\cite{gidney2023_yoked_sc}.
    Yoked surface codes concatenate medium distance surface codes 
    (e.g., $d = 13$) with high-rate (\textit{not QLDPC})
    codes to mitigate the poor efficiency of the surface code.
    Yoked surface codes require no changes
    to existing superconducting quantum processors.
    However, they only offer about a $3\times$ improvement
    in encoding rate, whereas high-rate QLDPC codes can offer $10\times$ 
    or more.
    There are also unanswered questions regarding the efficacy of
    yoked surface codes as a basis for the memory subsystem in FTQCs.
    For example, unmeasured yoke checks can stall the execution
    of non-Cliffords from recently-loaded program 
    qubits~\cite{gidney_stack_exchange_yoke_blocking}.
    This paper studies a disaggregated memory hierarchy where the
    high-capacity memory subsystem is implemented using high-rate QLDPC codes,
    but we expect our results to generalize to memory hierarchies implemented
    using alternative architectures such as yoked surface codes.

\subsection{Heterogeneity in Quantum Computers}
    The limitations of monolithic architectures, whether they are
    monolithic in terms of hardware substrate, QEC code, or other
    characteristics, have been a concern for many years.
    \textbf{HetArch} studied the benefits of fast, low-coherence
    and slow, high-coherence qubits in a superconducting quantum
    processor and found that a heterogeneous microarchitecture can
    significantly reduce the error rate of logical qubits~\cite{stein2023_het_arch}.
    \textbf{Virtualized Logical Qubits} are an example of such a heterogeneous
    architecture~\cite{duckering2020_virtualized_logical_qubits}.
    \textbf{HetEC}, which was mentioned above, studies the benefits
    of using both surface codes and QLDPC codes within the same
    FTQC~\cite{stein2025_hetec}.
    Disaggregated FTQCs are an example of hardware-level and QEC-level
    heterogeneity in the same system.
    We identify performance bottlenecks in a disaggregated
    memory hierarchy and propose strategies for mitigating these
    bottlenecks.

\section{Discussion}
    \vspace{0.05in}\noindent
    \textbf{Timeliness of DA-FTQC Research:}
        The most pressing concern in quantum computing is the design of FTQCs, which
        are critical to achieving useful quantum advantage.
        Most vendors have the same goal of building a large-scale, monolithic FTQC.
        Unfortunately, each hardware platform has undesirable traits, such
        as high gate latency or limited connectivity~\cite{mude2025_neutral_atom_readout_denoising, 
                                                            viszlai2026_qsieve,
                                                            li2021_qsw_hw_codesign,
                                                            murali2020_crosstalk,
                                                            cain2026_oratomic_10k_shor,
                                                            xu2024_const_overhead_ftqc}.
        Disaggregated FTQCs (DA-FTQCs) are an alternative that aims to resolve
        the storage and instruction throughput constraints of existing hardware
        platforms.
        Research in DA-FTQCs is timely given increased industrial and government
        interest.
        The U.S. government is heavily funding research into systems that interface
        multiple hardware substrates~\cite{darpa_harq_2025}.
        Recently, Google has also created a neutral atom division, indicating that
        there may be industrial interest in disaggregation~\cite{neven2026_google_neutral_atom_initiative}.

    \vspace{0.05in}\noindent
    \textbf{QLDPC Codes on Superconducting Qubits:}
        There is great interest in realizing the Bivariate Bicycle codes specifically
        using superconducting qubits~\cite{yoder2025_tour_de_gross, 
                                            wang2026_gross_code_demo,
                                            gent2025_ibm_loon_progress},
        and as discussed in this paper, there are significant challenges towards
        reaching this goal.
        However, if such systems come to fruition, they still benefit from
        disaggregation as neutral atom systems can implement QLDPC codes
        that are more than $10\times$ more efficient than the Bivariate
        Bicycle codes~\cite{cain2026_oratomic_10k_shor}.
        While this paper studies a compute subsystem using surface codes,
        it is possible that future DA-FTQCs may use QLDPC codes of differing rates
        in the compute and memory subsystems.
        Our study examines the generic problem of high memory access latency, and we
        believe our contributions will translate to entirely QLDPC-based disaggregated
        memory hierarchies.

\section{Conclusion}
This paper studies FTQCs with disaggregated memory hierarchies, or \textit{disaggregated
FTQCs (DA-FTQCs)}.
DA-FTQCs implement the compute subsystem using a fast substrate
conducive to high instruction throughput, and implement the memory subsystem using a
densely-connected substrate which enables high capacity.
However, the DA-FTQC is limited by the slow speed of the memory subsystem, which
results in high memory access latencies (thousands of cycles).
Our studies find that a DA-FTQC is $13.4\times$ slower than an idealized FTQC with both
high performance and high capacity.

Our observation is that suboptimal memory access scheduling is responsible for this
$13.4\times$ slowdown.
Existing compilers do not directly optimize for metrics such as compute intensity or
memory-level parallelism (MLP) which reduce memory-related overheads.
To this end, we propose the \textit{High-Intensity (HINT)} memory access scheduler,
which optimizes the compute intensity and MLP of the memory stream.
HINT produces multiple scheduling decisions with varying compute intensity and MLP,
and then scores these decisions.
HINT chooses the decision with the best score.
HINT improves compute intensity and MLP by $7.4\times$ and $2.2\times$ relative to EIF,
thus reducing DA-FTQC slowdowns to $1.8\times$.

\section*{Appendix A. Additional Studies}
\begin{figure}[!htb]
        \centering
        \includegraphics[width=\columnwidth]{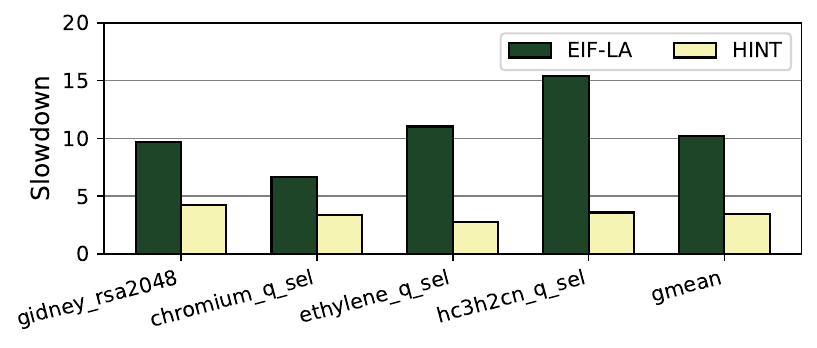}
        \caption{Slowdown of the memory-intensive workloads with a 64-qubit compute
                 subsystem relative to the idealized baseline. Lower is better.}
        \label{fig:memory_intensive_slowdown}
    \end{figure}

    After acceptance, we developed additional benchmarks which are highly memory intensive.
    These benchmarks include Gidney's 2025 implementation of factorization on
    RSA 2048~\cite{gidney2025_rsa_factorization} and qubitization circuits.
    Figure~\ref{fig:memory_intensive_slowdown} shows the slowdown of a DA-FTQC using
    EIF-LA and HINT on these benchmarks relative to the idealized baseline.
    These evaluations are performed with a compute subsystem capacity of 64 as we found that
    lower capacities did not provide meaningful results.
    As shown, EIF-LA and HINT incur geometric-mean slowdowns of
    $10.2\times$ and $3.5\times$, respectively.

    These results indicate two future research directions.
    First, these studies show that there remains substantial 
    headroom to improve upon HINT during compilation.
    Second, our analyses of \texttt{gidney\_rsa2048} and \texttt{hc3h2cn\_q\_sel}
    show that these benchmarks repeatedly stream program qubits from the memory
    subsystem, limiting performance.
    A potential solution to this problem would be expanding the two-level hierarchy studied
    in this paper into a three-level hierarchy containing an intermediate memory tier that
    operates like a prefetch 
    buffer\footnote{This idea was explored in Trident, which is a concurrent
    work that studies memory-related bottlenecks in yoked surface codes~\cite{mamak2026_trident}.}.
    This prefetch buffer would lie on the same hardware substrate as the compute subsystem.

    However, disaggregation complicates the design of a multi-level memory hierarchy.
    The bandwidth of the memory subsystem fundamentally limits the performance of any prefetcher.
    If there is insufficient bandwidth available for prefetching, then high-latency accesses are
    unavoidable.
    So, a high-bandwidth memory subsystem is desirable.
    Increasing the bandwidth of the memory subsystem can be done in two ways.
    First, the ancilla systems enabling Pauli-product measurements within or across code blocks can be augmented
    to use \textit{parallel surgery}~\cite{cowtan2026_parallel_logical_measurements,zhou2026_parallel_algebraic_surgery},
    but this incurs an additional
    $O(B\lg B)$ physical qubit overhead.
    The memory subsystem can also use smaller, less storage-efficient code blocks so that there is more
    ``block-level" parallelism, but such an architecture uses more physical qubits than one that would use
    larger code blocks that are more storage-efficient.
    Consequently, there is an inherent tradeoff between memory bandwidth and memory capacity.
    We believe this tension exposes a fertile area of research for future work as there appears to be
    ``no free lunch."

\bibliographystyle{IEEEtran}
\bibliography{refs}

@misc{ibm_cisco_quantum_network_2025,
  title        = {{IBM and Cisco Announce Plans to Build a Network of Large-Scale, Fault-Tolerant Quantum Computers}},
  author       = {{IBM and Cisco}},
  howpublished = {IBM Newsroom Press Release},
  month        = nov,
  year         = {2025},
  note         = {\url{https://newsroom.ibm.com/2025-11-20-ibm-and-cisco-announce-plans-to-build-a-network-of-large-scale,-fault-tolerant-quantum-computers}},
}

@misc{darpa_harq_2025,
  title        = {{Heterogeneous Architectures for Quantum (HARQ)}},
  author       = {{Defense Advanced Research Projects Agency (DARPA)}},
  howpublished = {Program Solicitation DARPA-PS-25-31, Microsystems Technology Office},
  year         = {2025},
  note         = {Program Manager: Justin Cohen. Proposers Day: August 8, 2025.
                  \url{https://www.darpa.mil/research/programs/heterogeneous-architectures-for-quantum}},
}

@article{shor1999_polynomial,
  title={Polynomial-time algorithms for prime factorization and discrete logarithms on a quantum computer},
  author={Shor, Peter W},
  journal={SIAM review},
  year={1999},
  publisher={SIAM}
}

@article{reiher2017_nitrogen_fixation,
author = {Markus Reiher  and Nathan Wiebe  and Krysta M. Svore  and Dave Wecker  and Matthias Troyer },
title = {Elucidating reaction mechanisms on quantum computers},
journal = {Proceedings of the National Academy of Sciences},
volume = {114},
number = {29},
pages = {7555-7560},
year = {2017},
doi = {10.1073/pnas.1619152114},
URL = {https://www.pnas.org/doi/abs/10.1073/pnas.1619152114},
eprint = {https://www.pnas.org/doi/pdf/10.1073/pnas.1619152114}}

@article{lee2021_qchem_tensor_contract,
	doi = {10.1103/prxquantum.2.030305},
	year = 2021,
	month = {jul},
	publisher = {American Physical Society ({APS})},  
	volume = {2},
	number = {3},
	author = {Joonho Lee and Dominic W. Berry and Craig Gidney and William J. Huggins and Jarrod R. McClean and Nathan Wiebe and Ryan Babbush},
	title = {Even More Efficient Quantum Computations of Chemistry Through Tensor Hypercontraction},
	journal = {{PRX} Quantum}
}

@article{childs2018_first_qsim,
	doi = {10.1073/pnas.1801723115},
	year = 2018,
	month = {sep},
	publisher = {Proceedings of the National Academy of Sciences},
	volume = {115},
	number = {38},
	pages = {9456--9461},
	author = {Andrew M. Childs and Dmitri Maslov and Yunseong Nam and Neil J. Ross and Yuan Su},
	title = {Toward the first quantum simulation with quantum speedup},
	journal = {Proceedings of the National Academy of Sciences}
}

@article{kivlichan2020_qsim_electrons,
	doi = {10.22331/q-2020-07-16-296},
	year = 2020,
	month = {jul},
	publisher = {Verein zur Forderung des Open Access Publizierens in den Quantenwissenschaften},
	volume = {4},
	pages = {296},
	author = {Ian D. Kivlichan and Craig Gidney and Dominic W. Berry and Nathan Wiebe and Jarrod McClean and Wei Sun and Zhang Jiang and Nicholas Rubin and Austin Fowler and Al{\'{a}
}n Aspuru-Guzik and Hartmut Neven and Ryan Babbush},
	title = {Improved Fault-Tolerant Quantum Simulation of Condensed-Phase Correlated Electrons via Trotterization},
	journal = {Quantum}
}

@article{gidney2021_rsa_factorization,
	doi = {10.22331/q-2021-04-15-433},
	year = 2021,
	month = {apr},
	publisher = {Verein zur Forderung des Open Access Publizierens in den Quantenwissenschaften},
	volume = {5},
	pages = {433},
	author = {Craig Gidney and Martin Eker{\aa}
},
	title = {How to factor 2048 bit {RSA} integers in 8 hours using 20 million noisy qubits},
	journal = {Quantum}
}

@article{gidney2025_rsa_factorization,
  title={How to factor 2048 bit RSA integers with less than a million noisy qubits},
  author={Gidney, Craig},
  journal={arXiv preprint arXiv:2505.15917},
  year={2025}
}

@article{mcardle2025_fast_for_the_curious,
  title={The Fast for the Curious: How to accelerate fault-tolerant quantum applications},
  author={McArdle, Sam and Dalzell, Alexander M and Kubica, Aleksander and Brand{\~a}o, Fernando GSL},
  journal={arXiv preprint arXiv:2510.26078},
  year={2025}
}

@article{webster2026_pinnacle,
  title={The Pinnacle Architecture: Reducing the cost of breaking RSA-2048 to 100 000 physical qubits using quantum LDPC codes},
  author={Webster, Paul and Berent, Lucas and Chandra, Omprakash and Hockings, Evan T and Baspin, Nou{\'e}dyn and Thomsen, Felix and Smith, Samuel C and Cohen, Lawrence Z},
  journal={arXiv preprint arXiv:2602.11457},
  year={2026}
}

@inproceedings{stein2025_hetec,
  title={HetEC: Architectures for Heterogeneous Quantum Error Correction Codes},
  author={Stein, Samuel and Xu, Shifan and Cross, Andrew W and Yoder, Theodore J and Javadi-Abhari, Ali and Liu, Chenxu and Liu, Kun and Zhou, Zeyuan and Guinn, Charlie and Ding, Yufei and others},
  booktitle={Proceedings of the 30th ACM International Conference on Architectural Support for Programming Languages and Operating Systems, Volume 2},
  pages={515--528},
  year={2025}
}

@article{viszlai2023_bb_codes,
  title={Matching generalized-bicycle codes to neutral atoms for low-overhead fault-tolerance},
  author={Viszlai, Joshua and Yang, Willers and Lin, Sophia Fuhui and Liu, Junyu and Nottingham, Natalia and Baker, Jonathan M and Chong, Frederic T},
  journal={arXiv preprint arXiv:2311.16980},
  year={2023}
}

@article{yoder2025_tour_de_gross,
  title={Tour de gross: A modular quantum computer based on bivariate bicycle codes},
  author={Yoder, Theodore J and Schoute, Eddie and Rall, Patrick and Pritchett, Emily and Gambetta, Jay M and Cross, Andrew W and Carroll, Malcolm and Beverland, Michael E},
  journal={arXiv preprint arXiv:2506.03094},
  year={2025}
}

@article{bravyi2023_gross_codes,
  title={High-threshold and low-overhead fault-tolerant quantum memory},
  author={Bravyi, Sergey and Cross, Andrew W and Gambetta, Jay M and Maslov, Dmitri and Rall, Patrick and Yoder, Theodore J},
  journal={arXiv preprint arXiv:2308.07915},
  year={2023}
}

@article{gidney2023_yoked_sc,
  title={Yoked surface codes},
  author={Gidney, Craig and Newman, Michael and Brooks, Peter and Jones, Cody},
  journal={arXiv preprint arXiv:2312.04522},
  year={2023}
}

@inproceedings{vittal2024_fpn,
  title={Flag-Proxy Networks: Overcoming the Architectural, Scheduling and Decoding Obstacles of Quantum LDPC Codes},
  author={Vittal, Suhas and Javadi-Abhari, Ali and Cross, Andrew W and Bishop, Lev S and Qureshi, Moinuddin},
  booktitle={2024 57th IEEE/ACM International Symposium on Microarchitecture (MICRO)},
  pages={718--734},
  year={2024},
  organization={IEEE}
}

@article{wang2026_gross_code_demo,
  title={Demonstration of low-overhead quantum error correction codes},
  author={Wang, Ke and Lu, Zhide and Zhang, Chuanyu and Liu, Gongyu and Chen, Jiachen and Wang, Yanzhe and Wu, Yaozu and Xu, Shibo and Zhu, Xuhao and Jin, Feitong and others},
  journal={Nature Physics},
  pages={1--7},
  year={2026},
  publisher={Nature Publishing Group UK London}
}

@online{gent2025_ibm_loon_progress,
    author    = {Gent, Edd},
    title     = {{IBM} Tackles New Approach to Quantum Error Correction},
    year      = {2025},
    month     = jun,
    day       = {10},
    journal   = {{IEEE} Spectrum},
    url       = {https://spectrum.ieee.org/ibm-quantum-error-correction-starling},
    urldate   = {2026-03-01}
}

@article{ye2025_trapped_ion_chains,
  title={Quantum error correction for long chains of trapped ions},
  author={Ye, Min and Delfosse, Nicolas},
  journal={arXiv preprint arXiv:2503.22071},
  year={2025}
}

@inproceedings{khan2025_moveless,
  author    = {Sahil Khan and Suhas Vittal and Kenneth Brown and Jonathan Baker},
  title     = {Moveless: Minimizing QEC Overhead on QCCDs via Versatile Execution and Low Excess Shuttling},
  booktitle = {Proceedings of the IEEE International Conference on Quantum Computing and Engineering (QCE ’25)},
  year      = {2025},
  month     = {Sept},
  address   = {Albuquerque, NM, USA},
  url       = {https://arxiv.org/abs/2508.03914}
}

@article{poole2025_architecture,
  title={Architecture for fast implementation of quantum low-density parity-check codes with optimized Rydberg gates},
  author={Poole, C and Graham, TM and Perlin, MA and Otten, M and Saffman, M},
  journal={Physical Review A},
  volume={111},
  number={2},
  pages={022433},
  year={2025},
  publisher={APS}
}

@article{mude2025_neutral_atom_readout_denoising,
  title={Enabling Fast and Accurate Neutral Atom Readout through Image Denoising},
  author={Mude, Chaithanya Naik and Phuttitarn, Linipun and Maurya, Satvik and Sinha, Kunal and Saffman, Mark and Tannu, Swamit},
  journal={arXiv preprint arXiv:2510.25982},
  year={2025}
}

@article{cross2024_gauge_fixed_surgery,
  title={Improved QLDPC surgery: Logical measurements and bridging codes},
  author={Cross, Andrew W and He, Zhiyang and Rall, Patrick J and Yoder, Theodore J},
  journal={arXiv preprint arXiv:2407.18393},
  year={2024}
}

@article{yost2020_tsvs,
  title={Solid-state qubits integrated with superconducting through-silicon vias},
  author={Yost, Donna-Ruth W and Schwartz, Mollie E and Mallek, Justin and Rosenberg, Danna and Stull, Corey and Yoder, Jonilyn L and Calusine, Greg and Cook, Matt and Das, Rabindra and Day, Alexandra L and others},
  journal={npj Quantum Information},
  volume={6},
  number={1},
  pages={59},
  year={2020},
  publisher={Nature Publishing Group UK London}
}

@article{rosenberg2017_3d_packaging_qubits,
  title={3D integrated superconducting qubits},
  author={Rosenberg, D and Kim, D and Das, R and Yost, D and Gustavsson, S and Hover, D and Krantz, P and Melville, A and Racz, L and Samach, GO and others},
  journal={npj quantum information},
  volume={3},
  number={1},
  pages={42},
  year={2017},
  publisher={Nature Publishing Group UK London}
}

@article{mayer2025_3d_superconducting_qubits,
  title={3D-Integrated Superconducting qubits: CMOS-Compatible, Wafer-Scale Processing for Flip-Chip Architectures},
  author={Mayer, T and Bender, H and Lang, SJK and Luo, Z and Weber, J and Guizan, C Moran and Dhieb, C and Zahn, D and Schwarzenbach, L and Hell, W and others},
  journal={arXiv preprint arXiv:2505.04337},
  year={2025}
}

@article{tremblay2022_hgp_multilayer,
  title={Constant-overhead quantum error correction with thin planar connectivity},
  author={Tremblay, Maxime A and Delfosse, Nicolas and Beverland, Michael E},
  journal={Physical Review Letters},
  volume={129},
  number={5},
  pages={050504},
  year={2022},
  publisher={APS}
}

@article{calderbank1996_css_codes,
  title={Good quantum error-correcting codes exist},
  author={Calderbank, A Robert and Shor, Peter W},
  journal={Physical Review A},
  volume={54},
  number={2},
  pages={1098},
  year={1996},
  publisher={APS}
}

@article{dennis2001_surface_codes,
   title={Topological quantum memory},
   volume={43},
   ISSN={1089-7658},
   url={http://dx.doi.org/10.1063/1.1499754},
   DOI={10.1063/1.1499754},
   number={9},
   journal={Journal of Mathematical Physics},
   publisher={AIP Publishing},
   author={Dennis, Eric and Kitaev, Alexei and Landahl, Andrew and Preskill, John},
   year={2002},
   month={Sep},
   pages={4452–4505} }

@article{fowler2012_surface,
  title={Surface codes: Towards practical large-scale quantum computation},
  author={Fowler, Austin G and Mariantoni, Matteo and Martinis, John M and Cleland, Andrew N},
  journal={Physical Review A},
  volume={86},
  number={3},
  pages={032324},
  year={2012},
  publisher={APS}
}

@article{horsman2012_surface_code_lattice_surgery,
  title={Surface code quantum computing by lattice surgery},
  author={Horsman, Dominic and Fowler, Austin G and Devitt, Simon and Van Meter, Rodney},
  journal={New Journal of Physics},
  volume={14},
  number={12},
  pages={123011},
  year={2012},
  publisher={IOP Publishing}
}

@article{litinski2019_game_of_surface_codes,
  title={A game of surface codes: Large-scale quantum computing with lattice surgery},
  author={Litinski, Daniel},
  journal={Quantum},
  volume={3},
  pages={128},
  year={2019},
  publisher={Verein zur F{\"o}rderung des Open Access Publizierens in den Quantenwissenschaften}
}

@article{litinski2019_msd,
  title={Magic state distillation: Not as costly as you think},
  author={Litinski, Daniel},
  journal={Quantum},
  volume={3},
  pages={205},
  year={2019},
  publisher={Verein zur F{\"o}rderung des Open Access Publizierens in den Quantenwissenschaften}
}

@article{gidney2024_cultivation,
  title={Magic state cultivation: growing T states as cheap as CNOT gates},
  author={Gidney, Craig and Shutty, Noah and Jones, Cody},
  journal={arXiv preprint arXiv:2409.17595},
  year={2024}
}

@article{tillich2013_hgp_codes,
  title={Quantum LDPC codes with positive rate and minimum distance proportional to the square root of the blocklength},
  author={Tillich, Jean-Pierre and Z{\'e}mor, Gilles},
  journal={IEEE Transactions on Information Theory},
  volume={60},
  number={2},
  pages={1193--1202},
  year={2013},
  publisher={IEEE}
}

@inproceedings{leverrier2015_expander_codes,
  title={Quantum expander codes},
  author={Leverrier, Anthony and Tillich, Jean-Pierre and Z{\'e}mor, Gilles},
  booktitle={2015 IEEE 56th Annual Symposium on Foundations of Computer Science},
  pages={810--824},
  year={2015},
  organization={IEEE}
}

@article{breuckmann2021_balanced_product_codes,
  title={Balanced product quantum codes},
  author={Breuckmann, Nikolas P and Eberhardt, Jens N},
  journal={IEEE Transactions on Information Theory},
  volume={67},
  number={10},
  pages={6653--6674},
  year={2021},
  publisher={IEEE}
}

@article{higgott2023_hyperbolic_floquet_codes,
  title={Constructions and performance of hyperbolic and semi-hyperbolic Floquet codes},
  author={Higgott, Oscar and Breuckmann, Nikolas P},
  journal={arXiv preprint arXiv:2308.03750},
  year={2023}
}

@inproceedings{murali2020_crosstalk,
  title={Software mitigation of crosstalk on noisy intermediate-scale quantum computers},
  author={Murali, Prakash and McKay, David C and Martonosi, Margaret and Javadi-Abhari, Ali},
  booktitle={ASPLOS},
  year={2020}
}

@inproceedings{li2021_qsw_hw_codesign,
  title={On the co-design of quantum software and hardware},
  author={Li, Gushu and Wu, Anbang and Shi, Yunong and Javadi-Abhari, Ali and Ding, Yufei and Xie, Yuan},
  booktitle={Proceedings of the Eight Annual ACM International Conference on Nanoscale Computing and Communication},
  pages={1--7},
  year={2021}
}

@misc{ibm2022_sherbrooke, title={IBM Quantum's highest performant system, yet}, url={https://research.ibm.com/blog/eagle-quantum-error-mitigation}, journal={IBM Research Blog}, publisher={IBM}, author={Steffen, Matthias and Chow, Jerry and Sheldon, Sarah and McClure, Doug}, year={2022}, month={Dec}}

@article{shor1995_qec,
  title={Scheme for reducing decoherence in quantum computer memory},
  author={Shor, Peter W},
  journal={Physical review A},
  volume={52},
  number={4},
  pages={R2493},
  year={1995},
  publisher={APS}
}

@inproceedings{patel2022_geyser,
  title={Geyser: a compilation framework for quantum computing with neutral atoms},
  author={Patel, Tirthak and Silver, Daniel and Tiwari, Devesh},
  booktitle={Proceedings of the 49th Annual International Symposium on Computer Architecture},
  pages={383--395},
  year={2022}
}

@article{tan2024_neutral_atom_compilation,
  title={Compiling quantum circuits for dynamically field-programmable neutral atoms array processors},
  author={Tan, Daniel Bochen and Bluvstein, Dolev and Lukin, Mikhail D and Cong, Jason},
  journal={Quantum},
  volume={8},
  pages={1281},
  year={2024},
  publisher={Verein zur F{\"o}rderung des Open Access Publizierens in den Quantenwissenschaften}
}

@inproceedings{murali2020_ion_trap,
  title={Architecting noisy intermediate-scale trapped ion quantum computers},
  author={Murali, Prakash and Debroy, Dripto M and Brown, Kenneth R and Martonosi, Margaret},
  booktitle={2020 ACM/IEEE 47th Annual International Symposium on Computer Architecture (ISCA)},
  pages={529--542},
  year={2020},
  organization={IEEE}
}

@article{pino2020_qccd,
  title={Demonstration of the QCCD trapped-ion quantum computer architecture},
  author={Pino, Juan M and Dreiling, Jennifer M and Figgatt, Caroline and Gaebler, John P and Moses, Steven A and Baldwin, C and Foss-Feig, M and Hayes, D and Mayer, K and Ryan-Anderson, C and others},
  journal={arXiv preprint arXiv:2003.01293},
  pages={28--29},
  year={2020}
}

@article{wang2024_optimizing_ftqc,
  title={Optimizing FTQC Programs through QEC Transpiler and Architecture Codesign},
  author={Wang, Meng and Liu, Chenxu and Stein, Samuel and Ding, Yufei and Das, Poulami and Nair, Prashant J and Li, Ang},
  journal={arXiv preprint arXiv:2412.15434},
  year={2024}
}

@misc{gscpp,
  author       = {{Pacific Northwest National Laboratory}},
  title        = {{NWQEC}: A toolkit for fault-tolerant quantum circuit transpilation and T-count optimization},
  year         = {2025},
  url          = {https://github.com/pnnl/nwqec},
  note         = {GitHub repository, accessed 2025-11-04},
}

@article{google2023_d5_surface_code,
  title={Suppressing quantum errors by scaling a surface code logical qubit},
  journal={Nature},
  volume={614},
  number={7949},
  pages={676--681},
  year={2023},
  publisher={Nature Publishing Group UK London}
}

@article{krinner2022_distance3_demonstration,
  title={Realizing repeated quantum error correction in a distance-three surface code},
  author={Krinner, Sebastian and Lacroix, Nathan and Remm, Ants and Di Paolo, Agustin and Genois, Elie and Leroux, Catherine and Hellings, Christoph and Lazar, Stefania and Swiadek, Francois and Herrmann, Johannes and others},
  journal={Nature},
  volume={605},
  number={7911},
  pages={669--674},
  year={2022},
  publisher={Nature Publishing Group UK London}
}

@article{google2024_distance7_sc,
  title={Quantum error correction below the surface code threshold},
  author={Acharya, Rajeev and Aghababaie-Beni, Laleh and Aleiner, Igor and Andersen, Trond I and Ansmann, Markus and Arute, Frank and Arya, Kunal and Asfaw, Abraham and Astrakhantsev, Nikita and Atalaya, Juan and others},
  journal={arXiv preprint arXiv:2408.13687},
  year={2024}
}

@article{ismail2025_star_neutral_atom,
  title={Transversal STAR architecture for megaquop-scale quantum simulation with neutral atoms},
  author={Ismail, Refaat and Chen, I and Zhao, Chen and Weiss, Ronen and Liu, Fangli and Zhou, Hengyun and Wang, Sheng-Tao and Sornborger, Andrew and Kornja{\v{c}}a, Milan},
  journal={arXiv preprint arXiv:2509.18294},
  year={2025}
}

@article{krishna2025_qldpc_limits,
  title={Tradeoffs on the volume of fault-tolerant circuits},
  author={Krishna, Anirudh and Z{\'e}mor, Gilles},
  journal={arXiv preprint arXiv:2510.03057},
  year={2025}
}

@misc{sycamoredatasheet,
    title  = "Quantum Computer Datasheet",
    author = "{Google Quantum AI}",
    note   = "\url{https://quantumai.google/hardware/datasheet/weber.pdf}",
    year   = "Accessed: June 19, 2021"
}

@inproceedings{jones2026_ion_trap_sc,
  author    = {Scott Jones and Prakash Murali},
  title     = {Architecting Scalable Trapped Ion Quantum Computers using Surface Codes},
  booktitle = {Proceedings of the 31st International Conference on Architectural Support for Programming Languages and Operating Systems (ASPLOS '26)},
  year      = {2026},
  publisher = {ACM},
  address   = {Pittsburgh, USA},
  month     = mar,
  note      = {To appear},
  url       = {https://arxiv.org/abs/2510.23519}
}

@article{bluvstein2025_querarb_system,
  title={A fault-tolerant neutral-atom architecture for universal quantum computation},
  author={Bluvstein, Dolev and Geim, Alexandra A and Li, Sophie H and Evered, Simon J and Bonilla Ataides, J Pablo and Baranes, Gefen and Gu, Andi and Manovitz, Tom and Xu, Muqing and Kalinowski, Marcin and others},
  journal={Nature},
  pages={1--3},
  year={2025},
  publisher={Nature Publishing Group UK London}
}

@article{smith2025_high_fidelity_single_qubit_gates,
  title = {Single-Qubit Gates with Errors at the ${10}^{\ensuremath{-}7}$ Level},
  author = {Smith, M. C. and Leu, A. D. and Miyanishi, K. and Gely, M. F. and Lucas, D. M.},
  journal = {Phys. Rev. Lett.},
  volume = {134},
  issue = {23},
  pages = {230601},
  numpages = {8},
  year = {2025},
  month = {Jun},
  publisher = {American Physical Society},
  doi = {10.1103/42w2-6ccy},
  url = {https://link.aps.org/doi/10.1103/42w2-6ccy}
}

@article{hughes2025_ti_smooth_gates,
  title={Trapped-ion two-qubit gates with $>$99.99\% fidelity without ground-state cooling},
  author={Hughes, AC and Srinivas, R and L{\"o}schnauer, CM and Knaack, HM and Matt, R and Ballance, CJ and Malinowski, M and Harty, TP and Sutherland, RT},
  journal={arXiv preprint arXiv:2510.17286},
  year={2025}
}

@article{muniz2025_atom_computing_yb_system,
  title={High-fidelity universal gates in the 171 Yb ground-state nuclear-spin qubit},
  author={Muniz, JA and Stone, M and Stack, DT and Jaffe, M and Kindem, JM and Wadleigh, L and Zalys-Geller, E and Zhang, X and Chen, C-A and Norcia, MA and others},
  journal={PRX Quantum},
  volume={6},
  number={2},
  pages={020334},
  year={2025},
  publisher={APS}
}

@article{cross2017_oq2,
  title={Open quantum assembly language},
  author={Cross, Andrew W and Bishop, Lev S and Smolin, John A and Gambetta, Jay M},
  journal={arXiv preprint arXiv:1707.03429},
  year={2017}
}

@inproceedings{pattison2025_constant_rate_distillation,
  title={Constant-Rate Entanglement Distillation for Fast Quantum Interconnects},
  author={Pattison, Christopher and Baranes, Gefen and Bonilla Ataides, Juan Pablo and Lukin, Mikhail D and Zhou, Hengyun},
  booktitle={Proceedings of the 52nd Annual International Symposium on Computer Architecture},
  pages={257--270},
  year={2025}
}

@article{cohen2022_ldst,
  title={Low-overhead fault-tolerant quantum computing using long-range connectivity},
  author={Cohen, Lawrence Z and Kim, Isaac H and Bartlett, Stephen D and Brown, Benjamin J},
  journal={Science Advances},
  volume={8},
  number={20},
  pages={eabn1717},
  year={2022},
  publisher={American Association for the Advancement of Science}
}

@article{zhao2024_transducer_470hz,
  title={Quantum-enabled continuous microwave-to-optics frequency conversion},
  author={Zhao, Han and Chen, William David and Kejriwal, Abhishek and Mirhosseini, Mohammad},
  journal={arXiv preprint arXiv:2406.02704},
  year={2024}
}

@article{xu2024_transducer_5khz,
  title={Light-induced microwave noise in superconducting microwave-optical transducers},
  author={Xu, Mingrui and Li, Chunzhen and Xu, Yuntao and Tang, Hong X},
  journal={Physical Review Applied},
  volume={21},
  number={1},
  pages={014022},
  year={2024},
  publisher={APS}
}

@article{shapourian2025_qdc_infra,
  title={Quantum data center infrastructures: A scalable architectural design perspective},
  author={Shapourian, Hassan and Kaur, Eneet and Sewell, Troy and Zhao, Jiapeng and Kilzer, Michael and Kompella, Ramana and Nejabati, Reza},
  journal={arXiv preprint arXiv:2501.05598},
  year={2025}
}

@article{zhao2025_mhz_rate_entanglement,
  title={Scalable MHz-Rate Entanglement Distribution in Low-Latency Quantum Networks Interconnecting Heterogeneous Quantum Processors},
  author={Zhao, Jiapeng and Xu, Yang and Lu, Xiyuan and Kaur, Eneet and Kilzer, Michael and Kompella, Ramana and Boyd, Robert W and Nejabati, Reza},
  journal={arXiv preprint arXiv:2504.05567},
  year={2025}
}

@inproceedings{zhao2025_ghz_reconfig,
  title={Quantum network with MHz entanglement distribution and GHz reconfigurability},
  author={Zhao, Jiapeng and Xu, Yang and Shapourian, Hassan and Lu, Xiyuan and Kaur, Eneet and Kilzer, Michael and Kompella, Ramana and Boyd, Robert and Nejabati, Reza},
  booktitle={Quantum 2.0},
  pages={QW3A--20},
  year={2025},
  organization={Optica Publishing Group}
}

@inproceedings{zhang2025_switch_qnet,
  title={SwitchQNet: Optimizing Distributed Quantum Computing for Quantum Data Centers with Switch Networks},
  author={Zhang, Hezi and Xu, Yiran and Hu, Haotian and Yin, Keyi and Shapourian, Hassan and Zhao, Jiapeng and Kompella, Ramana Rao and Nejabati, Reza and Ding, Yufei},
  booktitle={Proceedings of the 52nd Annual International Symposium on Computer Architecture},
  pages={1449--1463},
  year={2025}
}

@misc{ionq_remote_entanglement_2024,
  author = {IonQ},
  title  = {IonQ Demonstrates Remote Ion--Ion Entanglement, a Significant Milestone in Photonic Interconnects},
  howpublished = {IonQ press release / blog},
  month  = {Oct},
  year   = {2024},
  note   = {Describes collection of photons from separate trap wells and photon-mediated entanglement / networking steps.},
  url    = {https://ionq.com/news/ionq-demonstrates-remote-ion-ion-entanglement-a-significant-milestone-in}
}

@article{saha2025_atom_entanglement,
  title={High-fidelity remote entanglement of trapped atoms mediated by time-bin photons},
  author={Saha, Sagnik and Shalaev, Mikhail and O’Reilly, Jameson and Goetting, Isabella and Toh, George and Kalakuntla, Ashish and Yu, Yichao and Monroe, Christopher},
  journal={Nature Communications},
  volume={16},
  number={1},
  pages={2533},
  year={2025},
  publisher={Nature Publishing Group UK London}
}

@article{sawaya2024_hamlib,
  title={HamLib: A library of Hamiltonians for benchmarking quantum algorithms and hardware},
  author={Sawaya, Nicolas PD and Marti-Dafcik, Daniel and Ho, Yang and Tabor, Daniel P and Neira, David E Bernal and Magann, Alicia B and Premaratne, Shavindra and Dubey, Pradeep and Matsuura, Anne and Bishop, Nathan and others},
  journal={Quantum},
  volume={8},
  pages={1559},
  year={2024},
  publisher={Verein zur F{\"o}rderung des Open Access Publizierens in den Quantenwissenschaften}
}

@inproceedings{kobori2025_lsqca,
  title={Lsqca: Resource-efficient load/store architecture for limited-scale fault-tolerant quantum computing},
  author={Kobori, Takumi and Suzuki, Yasunari and Ueno, Yosuke and Tanimoto, Teruo and Todo, Synge and Tokunaga, Yuuki},
  booktitle={2025 IEEE International Symposium on High Performance Computer Architecture (HPCA)},
  pages={304--320},
  year={2025},
  organization={IEEE}
}

@inproceedings{stein2023_het_arch,
  title={Hetarch: Heterogeneous microarchitectures for superconducting quantum systems},
  author={Stein, Samuel and Sussman, Sara and Tomesh, Teague and Guinn, Charles and Tureci, Esin and Lin, Sophia Fuhui and Tang, Wei and Ang, James and Chakram, Srivatsan and Li, Ang and others},
  booktitle={Proceedings of the 56th Annual IEEE/ACM International Symposium on Microarchitecture},
  pages={539--554},
  year={2023}
}

@article{ang2024_arquin,
  title={Arquin: Architectures for multinode superconducting quantum computers},
  author={Ang, James and Carini, Gabriella and Chen, Yanzhu and Chuang, Isaac and Demarco, Michael and Economou, Sophia and Eickbusch, Alec and Faraon, Andrei and Fu, Kai-Mei and Girvin, Steven and others},
  journal={ACM Transactions on Quantum Computing},
  volume={5},
  number={3},
  pages={1--59},
  year={2024},
  publisher={ACM New York, NY}
}

@article{harper2025_surgery_vs_stability,
  title={Characterising the failure mechanisms of error-corrected quantum logic gates},
  author={Harper, Robin and Lain{\'e}, Constance and Hockings, Evan and McLauchlan, Campbell and Nixon, Georgia M and Brown, Benjamin J and Bartlett, Stephen D},
  journal={arXiv preprint arXiv:2504.07258},
  year={2025}
}

@article{gidney2022_stability_experiments,
  title={Stability experiments: The overlooked dual of memory experiments},
  author={Gidney, Craig},
  journal={Quantum},
  volume={6},
  pages={786},
  year={2022},
  publisher={Verein zur F{\"o}rderung des Open Access Publizierens in den Quantenwissenschaften}
}

@inproceedings{duckering2020_virtualized_logical_qubits,
  title={Virtualized logical qubits: A 2.5 d architecture for error-corrected quantum computing},
  author={Duckering, Casey and Baker, Jonathan M and Schuster, David I and Chong, Frederic T},
  booktitle={2020 53rd Annual IEEE/ACM International Symposium on Microarchitecture (MICRO)},
  pages={173--185},
  year={2020},
  organization={IEEE}
}

@online{gidney_stack_exchange_yoke_blocking,
  author = {Craig Gidney},
  title = {When and why wait for a yoke check before S gate corrections? https://quantumcomputing.stackexchange.com/questions/45972/when-and-why-wait-for-a-yoke-check-before-s-gate-corrections},
  year = 2026,
  url = {https://quantumcomputing.stackexchange.com/questions/45972/when-and-why-wait-for-a-yoke-check-before-s-gate-corrections},
  urldate = {2026-02-02}
}

@article{ross2014_gridsynth,
  title={Optimal ancilla-free Clifford+ T approximation of z-rotations},
  author={Ross, Neil J and Selinger, Peter},
  journal={arXiv preprint arXiv:1403.2975},
  year={2014}
}

@inproceedings{grover1996_algorithm,
  title={A fast quantum mechanical algorithm for database search},
  author={Grover, Lov K},
  booktitle={Proceedings of the twenty-eighth annual ACM symposium on Theory of computing},
  pages={212--219},
  year={1996}
}

@article{xu2024_const_overhead_ftqc,
  title={Constant-overhead fault-tolerant quantum computation with reconfigurable atom arrays},
  author={Xu, Qian and Bonilla Ataides, J Pablo and Pattison, Christopher A and Raveendran, Nithin and Bluvstein, Dolev and Wurtz, Jonathan and Vasi{\'c}, Bane and Lukin, Mikhail D and Jiang, Liang and Zhou, Hengyun},
  journal={Nature Physics},
  volume={20},
  number={7},
  pages={1084--1090},
  year={2024},
  publisher={Nature Publishing Group UK London}
}

@article{cain2026_oratomic_10k_shor,
  title={Shor's algorithm is possible with as few as 10,000 reconfigurable atomic qubits},
  author={Cain, Madelyn and Xu, Qian and King, Robbie and Picard, Lewis RB and Levine, Harry and Endres, Manuel and Preskill, John and Huang, Hsin-Yuan and Bluvstein, Dolev},
  journal={arXiv preprint arXiv:2603.28627},
  year={2026}
}

@misc{ibm_cisco_transduction_rfp_2026,
    title     = {{Cisco/IBM RFP -- Microwave to Optical Transduction for Quantum Computing Interconnect}},
    author    = {{Cisco Research and IBM}},
    year      = {2026},
    month     = mar,
    url       = {https://research.cisco.com/open-rfps/74},
    note      = {Invitation Code: RFP-26-05}
}

@misc{neven2026_google_neutral_atom_initiative,
    author    = {Hartmut Neven},
    title     = {{Building Superconducting and Neutral Atom Quantum Computers}},
    year      = {2026},
    month     = mar,
    publisher = {Google},
    url       = {https://blog.google/innovation-and-ai/technology/research/neutral-atom-quantum-computers/},
    note      = {Google Blog}
}

@article{viszlai2026_qsieve,
  title={qSIEVE: Efficient qLDPC Memory via Systolic Movement in Atom Arrays},
  author={Viszlai, Joshua and Yang, Willers and Lin, Sophia and Liu, Junyu and Nottingham, Natalia and Baker, Jonathan and Chong, Frederic},
  journal={ACM Transactions on Quantum Computing},
  volume={7},
  number={2},
  pages={1--26},
  year={2026},
  publisher={ACM New York, NY}
}

@article{babbush2026_ecc,
  title={Securing elliptic curve cryptocurrencies against quantum vulnerabilities: Resource estimates and mitigations},
  author={Babbush, Ryan and Zalcman, Adam and Gidney, Craig and Broughton, Michael and Khattar, Tanuj and Neven, Hartmut and Bergamaschi, Thiago and Drake, Justin and Boneh, Dan},
  journal={arXiv preprint arXiv:2603.28846},
  year={2026}
}

@misc{haner2026_ionq_ecc256,
      title={Computing 256-bit elliptic curve discrete logarithms in 26 days on a fault-tolerant trapped-ion quantum computer with 20,000 qubits}, 
      author={Thomas Häner and Felix Tripier and Jacob Young and Michael Naehrig and Andrii Maksymov and Safwan Alam and Dmitri Maslov and Matthew Parrott and Yvette de Sereville and Jordan Sullivan and Mark Webster and Nicolas Delfosse and John Gamble and Martin Roetteler},
      year={2026},
      eprint={2609.05625},
      archivePrefix={arXiv},
      primaryClass={quant-ph},
      url={https://arxiv.org/abs/2609.05625}, 
}

@article{beauregard2002_shor,
  title={Circuit for Shor's algorithm using 2n+ 3 qubits},
  author={Beauregard, Stephane},
  journal={arXiv preprint quant-ph/0205095},
  year={2002}
}

@article{qureshi2006_mlp_aware_cache_repl,
  title={A case for MLP-aware cache replacement},
  author={Qureshi, Moinuddin K and Lynch, Daniel N and Mutlu, Onur and Patt, Yale N},
  journal={ACM SIGARCH Computer Architecture News},
  volume={34},
  number={2},
  pages={167--178},
  year={2006},
  publisher={ACM, New York, NY, USA}
}

@article{mamak2026_trident,
  title={Trident: Efficient Load Verification for Yoked Surface Codes using a Three-Level Memory Hierarchy},
  author={Mamak, Gunagya Singh and Vittal, Suhas and Dubey, Kabir and Smith, Kaitlin N. and Qureshi, Moinuddin K.},
  journal={arXiv preprint arXiv:2610.32152},
  year={2026},
  url={https://arxiv.org/abs/2610.32152}
}

@article{cowtan2026_parallel_logical_measurements,
  title={Parallel Logical Measurements via Quantum Code Surgery},
  author={Cowtan, Alexander and He, Zhiyang and Williamson, Dominic J. and Yoder, Theodore J.},
  journal={PRX Quantum},
  volume={7},
  pages={020325},
  year={2026},
  doi={10.1103/gj8x-n5gg}
}

@article{zhou2026_parallel_algebraic_surgery,
  title={Parallel algebraic surgery for {qLDPC} codes with constant shuttling depth},
  author={Zhou, Tian-Gang and Gu, Boren and Eisert, Jens and Zhao, Chen},
  journal={arXiv preprint arXiv:2609.39874},
  year={2026},
  url={https://arxiv.org/abs/2609.39874}
}

\end{document}